\documentclass[12pt]{article}
\usepackage[T1]{fontenc}
\usepackage{amsfonts}
\usepackage{latexsym}
\usepackage{dsfont}
\usepackage{amsmath}
\usepackage{amssymb}
\usepackage{amsthm}
\usepackage{mathrsfs}
\usepackage[nosort]{cite}
\usepackage{setspace}
\usepackage{color}
\usepackage{graphicx}
\usepackage{accents}
\usepackage[font=small,labelfont=bf]{caption}
\usepackage{soul}
\usepackage{slashed}
\usepackage{bbold}

\usepackage[utf8]{inputenc}
\usepackage{geometry}

\usepackage{tikz}
\usetikzlibrary{arrows.meta,backgrounds,calc,fit,positioning,scopes,shadows}

\makeatletter
\def\tikzsavelastnodename#1{\let#1=\tikz@last@fig@name}
\makeatother

\usepackage[hidelinks]{hyperref}
\hypersetup{
colorlinks=false,
citecolor= blue,
linkcolor= blue,
urlcolor= blue,
breaklinks=true
}
\usepackage{cleveref}
\crefformat{section}{\S#2#1#3} % see manual of cleveref, section 8.2.1
\crefformat{subsection}{\S#2#1#3}
\crefformat{subsubsection}{\S#2#1#3}

\numberwithin{equation}{section}
\makeatletter
 \let\old@startsection=\@startsection
 \let\oldl@section=\l@section
 \renewcommand{\@startsection}[6]{\old@startsection{#1}{#2}{#3}{#4}{#5}{#6\mathversion{bold}}}
 \renewcommand{\l@section}[2]{\oldl@section{\mathversion{bold}#1}{#2}}
\makeatother

\def\dd{\text{d}}

\def\rmi{\mathrm{i}}
\def\rmd{\mathrm{d}}

\begin{document}

%%%%%%%%%%%%% TITLE %%%%%%%%%%%%%%%%%%%%%%%%%

\begin{titlepage}
\begin{center}
%\today
\vspace*{-1.0cm}
\hfill {\footnotesize December 2026}

\vspace{1.0cm}

{\LARGE  {\fontfamily{lmodern}\selectfont \bf Carroll Matter(s)}} \\[.2cm]

\vskip 1.5cm
\textsc{Eric A. Bergshoeff$^{\,a}$, Andrea Fontanella$^{\, b, c}$} and \textsc{Jan Rosseel$^{\,d}$} \\
\vskip 1.2cm

\begin{small}
{}$^a$ \textit{Van Swinderen Institute, University of Groningen \\
Nijenborgh 3, 9747 AG Groningen, The Netherlands} \\
\vspace{1mm}
\href{mailto:e.a.bergshoeff[at]rug.nl}{\texttt{e.a.bergshoeff[at]rug.nl}}

\vspace{5mm}
{}$^{b}$ \textit{School of Mathematical and Statistical Sciences, \\ 
University of Galway, University Road, Galway H91 TK33, Ireland} \\
\vspace{1mm}
\href{mailto:andrea.fontanella[at]universityofgalway.ie}{\texttt{andrea.fontanella[at]universityofgalway.ie}}

\vspace{5mm}

{}$^c$ \textit{School of Mathematics $\&$ Hamilton Mathematics Institute, \\
Trinity College Dublin, Ireland}\\

\vspace{5mm}

{}$^d$ \textit{Division of Theoretical Physics, Rudjer Bo\v{s}kovi\'c Institute, \\
Bijeni\v{c}ka 54, 10000 Zagreb, Croatia} \\
\vspace{1mm}
\href{mailto:Jan.Rosseel[at]irb.hr}{\texttt{Jan.Rosseel[at]irb.hr}}

\end{small}
\end{center}

\vskip 0.5 cm
\begin{abstract}
\noindent We construct supersymmetric Carroll matter multiplets on a  Carroll geometry with a $p$-brane foliation in different dimensions $D$. Our focus is on supermultiplets with fermions that transform under Carroll boosts in a non-trivial way. For minimal supersymmetry, we classify such fermions for
$2 \le D \le 11$ and $0  \le p \le D-2$.  We find that different irreducibility conditions on the fermions lead to a different classification.

We give two examples of  multiplets   with minimal supersymmetry and a string foliation,  namely a $10D$ Carroll vector multiplet and a $4D$ Carroll Wess-Zumino multiplet. In both cases we find that the commutator of two Carroll supersymmetries gives a translation in a direction longitudinal to the string. We also discuss two examples of particle Carroll limits with $\mathcal{N}=2$ extended supersymmetry, namely of a standard and a tachyonic hypermultiplet. The limit of the tachyonic hypermultiplet leads to a Lagrangian that supersymmetrises magnetic Carroll scalars.

\end{abstract}

\end{titlepage}

\tableofcontents
\vspace{5mm}
\hrule

%%%%%%%%%%%%%%%%%%% BODY %%%%%%%%%%%%%%%%%%

\setcounter{section}{0}
\setcounter{footnote}{0}

\section{Introduction}

Carroll symmetries and Carroll geometry have gained considerable interest in the last few years, see, e.g., the recent  review papers \cite{Bagchi:2025vri,Ruzziconi:2026bix, Nguyen:2025zhg}. The applications cover a wide range of topics in gravity ranging from Carrollian aspects of flat space holography, see e.g. \cite{Duval:2014uva,Bagchi:2022emh,Donnay:2022aba},  black hole horizons \cite{Donnay:2019jiz}, black hole singularities \cite{Oling:2024vmq} and even dark energy and cosmology \cite{deBoer:2021jej, Ballesteros:2026saq}. 
Carroll fermions have been studied in different contexts  in \cite{Banerjee:2022ocj,Koutrolikos:2023evq,Bergshoeff:2023vfd, Bergshoeff:2024ytq, Grumiller:2025rtm, Ekiz:2025hdn, Zheng:2025cuw, Bruce:2026yvw, Bulunur:2026yav, Bagchi:2026lgk, Bagchi:2026emg, Majumdar:2026iol, Campoleoni:2026wja, Ergec:2026rmb, Parekh:2026wri}, with applications in superconformal field theory \cite{Bagchi:2022owq}, supergravity \cite{Henneaux:2026dfc, Ballesteros:2026bqe, Lescano:2026hxd}, as well as condensed matter physics \cite{Bagchi:2022eui}.

The purpose of this work is to construct examples of Carroll supermultiplets on flat Carroll spacetimes with a generic $p$-brane foliation, with an emphasis on minimal supersymmetry. Focusing on the fermions of the supermultiplet, one may distinguish between two different types of Carroll fermion fields. The first type consists of fermions that do not have a non-trivial spin part in their transformation under Carroll boosts, whereas fermions of the second type transform non-trivially under boosts, i.e., they have a non-zero spin part in their boost transformation. We will indicate the first type of fermion as ``boost-invariant'', whereas from now on we will for simplicity reserve the term `Carroll fermions' for fermions of the second type. Of course, the boost-invariant Carroll fermion fields do have a non-trivial orbital part in their transformation under all the spacetime Carroll transformations.\,\footnote{Note that we no longer use the terminology of our previous paper \cite{Bergshoeff:2023vfd}, where we called the boost-invariant fermions ``electric'' and the other type ``magnetic''.} In this work, we will focus on constructing supermultiplets with Carroll fermions that transform non-trivially under boosts. For a Carroll spacetime with a particle foliation, the commutator of two supersymmetries may close on a time translation and/or a spatial translation. If all such commutators close only on a time translation, we will call the corresponding superalgebra ``electric''. If some of them also contain spatial translations, we will speak of a ``magnetic'' superalgebra. In case of a Carroll spacetime with a $p$-brane foliation, the electric and magnetic superalgebras are naturally generalised to ``longitudinal'' and ``transverse'' superalgebras, respectively.

So far, most studies on Carroll fermions have concentrated on   fermions that are defined on a $D$-dimensional Carroll geometry with a particle foliation. A Carroll fermion on such a geometry that transforms non-trivially under boosts can be constructed from an ultrarelativistic limit as follows. Starting from a  Dirac spinor $\Psi$, before taking the limit, one introduces two Carroll projection operators $P_\pm$ and correspondingly two projected spinors $\Psi_\pm$, see eqs.~\eqref{particle} and \eqref{projected} in the next section. Next, one redefines $\Psi_\pm$ in terms of new fields $\psi_\pm$ that involve a contraction parameter $\omega$, see eq.~\eqref{limit}. Note that in terms of these new fields $\psi_\pm$ the theory is still relativistic. The limit is then obtained by taking $\omega\to\infty$.\,\footnote{Note that $\omega\to\infty$ replaces $c\to 0$, as is often done in the literature.} The reason for using the projections is that one needs two fields to realise the Carroll boost transformation via the schematic sequence,
\begin{equation}\label{particlec}
{\rm Carroll\ boosts\,:} \hskip 1truecm \psi_-\ \ \rightarrow \ \ \psi_+\ \ \rightarrow\ \ 0 \, ,
\end{equation}
in the same way as one needs a separate time coordinate $t$ and spatial coordinates $x^a$,  $(a=1, \cdots, D-1)$,  to realise a Carroll boost as a spacetime symmetry:
\begin{equation}
{\rm Carroll\ boosts\,:} \hskip 1truecm t\ \ \rightarrow \ \ x^a\ \ \rightarrow\ \ 0 \,.
\end{equation}
Instead of projected spinors, one could also define projected gamma-matrices, like in \cite{Bagchi:2022eui}.

In this work, we will consider the generalisation of the particle foliation of Carroll geometry to a $p$-brane foliation in $D$ dimensions, where we distinguish between $p+1$ longitudinal directions, indexed by $A$, and $D-p-1$ transverse ones, indexed by $a$. Defining generalised Carroll projection operators $P_\pm(p)$ as in eq.~\eqref{kappa}, can be used to obtain generalised Carroll fermions that transform as in the particle case, given in eq.~\eqref{particlec}.\footnote{As we shall see, there is a third middle case, see eq. \eqref{middle_case} in section \ref{sec:algebra}, where a projected spinor does not transform under Carroll boosts. We will not consider this special case further in this paper.} Generically, a Dirac spinor corresponds to a reducible representation of the Lorentz algebra, whereas supersymmetric field theories are usually formulated in terms of irreducible spinors, that have the smallest number of independent components. For this reason, we also wish to extend the definition of Carroll fermions from limits of Dirac spinors to limits of irreducible spinors in $D$ dimensions. In order to define a Carroll fermion starting from an irreducible spinor, we must require consistency between applying the Carroll projections and imposing one of various possible irreducibility conditions on a Dirac spinor. We will show how this consistency condition leads to a classification of minimal Carroll fermions for any $p$ and $D$. Both generalisations, namely to $p$-brane foliations and minimal spinors, can be needed to discuss interesting Carrollian supersymmetric field theories. A particularly relevant example that we will consider, is the Carroll limit of a 10$D$ vector multiplet, that has minimal Majorana-Weyl spinors on a 10$D$ Carroll spacetime with a string foliation. 

\underline{This work is organised as follows.} In section 2, we study Carroll limits of projected irreducible spinors on a foliated Carroll geometry corresponding to a general $p$-brane  in $D$ dimensions. This leads to the classification of minimal Carroll fermions for general $D$ and $p$  given in Table 3. 
In section 3, we apply the Carroll limit to multiplets with minimal supersymmetry on a string foliated geometry, leading to supermultiplets with string Carroll fermions. In particular, we will work out the following two examples: (i) the $D=4$ Wess-Zumino multiplet, and (ii) the $D=10$ vector multiplet. 
In section 4, we will explore the possibility of taking Carroll limits with particle foliation of supermultiplets in $D=4$. Our classification shows that in $D=4$, minimally supersymmetric multiplets with Carroll fermions on a geometry with particle foliation do not exist. This will motivate us to relax the requirement of minimal supersymmetry, and consider the $\mathcal{N}=2$ hypermultiplet. We will discuss two examples: the standard and the tachyonic hypermultiplet. Finally, in section 5 we give our conclusions and a few speculations. Our conventions can be found in Appendix A. In Appendix B we give the full Carroll transformation rules of scalar, Carroll spinor and vector fields. Appendix C contains a few technical details about the computation of commutators of supersymmetry that are given in the main text. Appendix D reviews the particle Carroll $D=4$ Wess-Zumino multiplet, an $\mathcal{N}=1$ Carroll supermultiplet with boost-invariant Carroll fermions in a particle foliation.

%%%%%%%%%%%%%%%%%%%%%%%%%%%%%%%%%%%%%%%%%%%%%%%%%%%%%%%%%%%%%%%%%%%%%%%%%%%%%%%%%%%%%%%%%%%%%%%%%%%%%%%%%%%%%%%%%%%%%%%%%%%%%%%%%%%%%%%%%%%%%%%%%%%%%%%%%%%%%%%%%%%%%%%%%%%%%%%%%%%%%%%%%%%%%%%%%%%%%%%%%%%%%%%%%%%%%%%%%%%%%%%%%%%%%%%%%%%%%%%%%%%%%%%%%%%%%%%%%%%%%%%%

\section{Spinors on a Foliated Carroll Geometry} \label{sec:folspin}

Before defining their generalisation to arbitrary $p$-brane foliations, let us first review fermions on $D$-dimensional Carroll geometries with a particle ($p=0$) foliation \cite{Bergshoeff:2023vfd}. To obtain such a Carroll fermion, for which one half of the spinor components transforms under boosts to the other half as in eq.~\eqref{particlec}, one introduces the following two orthogonal projection operators $P_\pm$:\,\footnote{Similar projection operators to define non-relativistic fermions were already considered in \cite{Gomis:2004pw}.}
\begin{align}\label{particle}
  P_\pm \equiv \frac12 \big( \mathds{1} \pm \rmi \Gamma^0 \big) \,, \qquad \qquad  \text{obeying } \  P_\pm P_\pm = P_\pm \,, \ \ P_\pm P_\mp = 0 \,, \ \ P_\pm^\dagger = P_\pm  \,.
\end{align}
Note that these operators commute with the spatial rotations generated by $\Gamma_{ab}$,\,\footnote{Here, $a$, $b = 1, \cdots, D-1$ are spatial indices. We refer to the first paragraph of Appendix \ref{App:Conventions} for an explanation of the index notation used in this paper.} but not with $\Gamma_{0a}$ that generate boost transformations. 

Given a Dirac spinor $\Psi$, one defines two projected spinors $\Psi_\pm$ by
\begin{equation}\label{projected}
\Psi_\pm \equiv P_\pm\Psi\,.
\end{equation} 
Under Lorentz transformations, with parameters $\Lambda^{\hat A\hat B}$, $\Psi$ transforms as follows:
\begin{equation}\label{Lorentz}
\delta \Psi = -\frac{1}{4}\Lambda^{\hat A\hat B}\Gamma_{\hat A\hat B}\Psi\,.
\end{equation}
One can obtain a Carroll fermion and its transformation rule under Carroll boosts,\,\footnote{In this section, for the sake of classification, we will focus on the spin part of the Carroll boosts only. For convenience of the reader, we have given the full spacetime symmetry transformation rules, including transport terms and, besides Carroll boosts, also longitudinal and transverse (pseudo-)rotations, of not only spinor fields, but also of scalar and vector fields, in Appendix \ref{app:trafoapp}.} by first redefining $\Psi_\pm$ and $\Lambda^{\hat{A}\hat{B}}$ with a dimensionless contraction parameter $\omega$ as follows:
\begin{alignat}{3}\label{limit}
\Psi_\pm &=  \omega^{\pm 1/2 +\delta}\, P_\pm \, \psi_\pm  & \qquad \quad & \Leftrightarrow  \qquad \quad & 
\psi_\pm &=  \omega^{\mp 1/2 - \delta}\, P_\pm \, \Psi_\pm \, ,\\
\Lambda^{ab} &= \lambda^{ab}\,, & & & \Lambda^{0a} &= \frac{1}{\omega}\lambda^{0a}\,.
\end{alignat}
Here, $\delta$ is a free parameter, $\psi_\pm$ are the new fermion fields and $\lambda^{ab}$ and $ \lambda^{0a}$ are the new parameters of spatial rotations and boosts, respectively. Substituting these redefinitions into the relativistic rule \eqref{Lorentz}, one obtains the following transformation behaviour under boosts: 
\begin{equation}
\label{eq:particleboosts}
\delta \psi_+ =  0 + \mathcal{O}(\omega^{-2})\,,\hskip 2truecm \delta\psi_- = -\frac{1}{2}\lambda^{0a}\Gamma_{0a}\psi_+ \,.
\end{equation}
The Carroll limit is now defined as the limit in which $\omega\to \infty$. In this limit, the action of the resulting Carroll boosts is schematically given by eq.~\eqref{particlec}.

To extend the definition of a  Carroll fermion to $D$-dimensional Carroll geometries with a $p$-brane foliation, we consider the following two operators:
\begin{equation}\label{kappa}
P_\pm(p) \equiv  \frac12 \big( \mathds{1} \pm \rmi^\beta \Gamma^{01\cdots p} \big)\,,\hskip 2truecm 0 \le p \le D-2\,,
\end{equation}
where the $p+1$ directions $0,1,\cdots ,p$ are longitudinal to the $p$-brane and $\beta$ is either $0$ or $1$. In practice, we only consider $D\le 11$, so that $p$ can not be larger than nine. The number $\beta$ is fixed, by requiring that \eqref{kappa} are projection operators, i.e., that $P_{\pm}(p)$ obey:
\begin{align}
    P_{\pm}(p) P_{\pm}(p) = P_{\pm}(p) \,, \qquad \qquad \qquad P_{\pm}(p) P_{\mp}(p) = 0 \,.
\end{align}
In order for this to be true, $\beta$ needs to be given by:
\begin{equation}\label{beta}
\beta =1 \ \ \ {\rm for}\ p=0,3,4,7,8 \,, \hskip 2truecm
\beta =0 \ \ \ {\rm for}\  p=1,2,5,6,9\,.
\end{equation}
Note that $P_\pm(p=0)$ reduces to the projection operator $P_\pm$ defined in eq.~\eqref{particle} for a particle foliation.  Using that 
\begin{equation}
\Gamma^{0\dagger} = -\Gamma^0\,,\hskip 1.5truecm \Gamma^{i\dagger} = \Gamma^i\,, \hskip 1truecm (i=1, \cdots, p) \,,
\end{equation}
one finds that the values \eqref{beta} for $\beta$ also ensure that the projectors $P_{\pm}(p)$ are orthogonal, i.e., that the $P_{\pm}(p)$ are Hermitian.

The projected spinors
\begin{equation}
\label{eq:projspinorsp}
\Psi_\pm \equiv P_\pm(p)\Psi \,,
\end{equation}
transform covariantly under longitudinal and transverse (pseudo-)rotations, since both $\Gamma_{AB}$ and $\Gamma_{ab}$ commute with $\Gamma^{0 1 \cdots p}$. Using the identity
$P_\pm(p) \Gamma_{Aa} = \Gamma_{Aa} P_\mp(p)$, one can derive similar boost transformations as in the particle case \eqref{eq:particleboosts}. In particular, redefining $\Psi_\pm$ and the Lorentz transformation parameters $\Lambda^{\hat{A}\hat{B}}$ with a dimensionless parameter $\omega$ as follows:
\begin{eqnarray}\label{limitp}
&&\Psi_\pm =  \omega^{\pm 1/2 +\delta}\, P_\pm(p) \, \psi_\pm\hskip .5truecm \Leftrightarrow \hskip .5truecm
\psi_\pm =  \omega^{\mp 1/2 - \delta}\, P_\pm(p) \, \Psi_\pm \, ,\\[.1truecm]
&&\Lambda^{AB} = \lambda^{AB}\,,\hskip 1.5truecm \Lambda^{ab} = \lambda^{ab} \,, \hskip 1.5truecm \Lambda^{Aa} = \frac{1}{\omega}\lambda^{Aa}\,,
\end{eqnarray}
one finds that the $\omega \rightarrow \infty$ limit of \eqref{Lorentz} gives the following transformation rules under $p$-brane Carroll boosts with parameters $\lambda^{Aa}$:
\begin{equation}
\label{eq:Carrollboostpm}
\delta \psi_+ =  0 \,,\hskip 2truecm \delta\psi_- = -\frac{1}{2}\lambda^{Aa}\Gamma_{Aa}\psi_+ \,.
\end{equation}

Below, we discuss the possible irreducibility conditions on a spinor in different dimensions that are consistent with the $p$-brane Carroll projection operators that we defined in \eqref{kappa}. Here, by ``consistent'', we mean that the projection of a spinor that satisfies a certain irreducibility condition, obeys the same condition. Ignoring the $p$-brane Carroll projectors, our analysis closely follows that of 
\cite{VanProeyen:1999ni}. The dependence on $p$ only enters when considering the consistency between these irreducibility conditions and the projection operators \eqref{kappa}, since requiring such consistency typically restricts the allowed values of $p$.

The final result for dimensions $2 \le D \le 11$ is summarised in Table 3. This table contains all the cases where we can consider Carroll limits of matter multiplets with minimal, i.e.,~$\mathcal{N}=1$ supersymmetry. In section 3, we will discuss an example of a matter multiplet that has $\mathcal{N}=2$ supersymmetry and that thus goes beyond this table. Below, we discuss the different irreducibility conditions that one can impose on a Dirac spinor.

\paragraph{Dirac:\ {\bf D}}

In dimensions $D=5, 7$, one cannot impose any irreducibility condition on a single Dirac spinor. For such a Dirac spinor, requiring consistency with the projection operators \eqref{kappa} does not lead to any restrictions on the values of $p$, except that we take $0 \le p \le D-2$. We indicate this case with D in Table 3.

Alternatively, in these dimensions, it is always possible to consider a {\sl pair} of Dirac spinors that satisfy a so-called Symplectic Majorana (SM) condition. This effectively does not decrease the number of real components of the original {\sl single} Dirac spinor. However, consistency of the SM condition with the $p$-brane Carroll projections does lead to restrictions on $p$ and thus gives a different result for the Carroll fermions. We will discuss this case separately below. 

\paragraph{Weyl:\ {\bf L}  or {\bf R}}

For $D$ even, we may define Weyl projection operators
\begin{equation}
\label{eq:Weylprojs}
P_{\rm L} \equiv \frac{1}{2}\big( \mathds{1} + \Gamma_\star\big)\,,\hskip 1.5truecm P_{\rm R} \equiv \frac{1}{2} \big(\mathds{1}-\Gamma_\star\big) \,,
\end{equation}
with $\Gamma_\star$ defined in eq.~\eqref{gamma5}.

Given a Dirac spinor $\Psi$ we define left- and  right-chiral spinors as follows:
\begin{equation}
    \label{eq:LRWeylspinors}
\Psi_{\rm L} \equiv P_{\rm L}\Psi\,,\hskip 2truecm \Psi_{\rm R} \equiv P_{\rm R}\Psi\,.
\end{equation}
These so-called Weyl spinors have half the components of the original Dirac spinor. They are irreducible for $D= 4, 6$ and 8 only. The Weyl condition is consistent with the Carroll projectors when $P_L$ and $P_R$ commute with the projection operators $P_\pm(p)$. This happens for odd values of $p$ only, and we have indicated these cases for $D=4, 6$ and $8$ with L or R in Table 3. Weyl spinors do not occur in Table 3 for $D=2, 10$, since in those cases, they are reducible. In these dimensions, one can impose a further Majorana (M) condition on Weyl spinors, leading to irreducible so-called Majorana-Weyl (MW) spinors, whose number of real components equals a quarter of the original Dirac spinor. We will discuss the consistency of the MW condition with the projection operators $P_{\pm}(p)$ below. Note that in $D=4, 6$ and $8$, Weyl spinors are not the only possibility for irreducible spinors. In $D = 4$ and $8$, one can also define a Majorana condition on spinors, that leads to the same number of components as that of a Weyl spinor. For $D=6$, one can alternatively combine two Weyl spinors into a so-called Symplectic Majorana-Weyl (SMW) spinor which, like a Weyl spinor, also has half the components of a single Dirac spinor. As will be discussed below, and as is indicated in Table 3, consistency with the M and SMW conditions leads to different restrictions on $p$ than the Weyl condition.

\paragraph{Majorana: M  or \ $\bf M^{\pm}$}

Following \cite{VanProeyen:1999ni}, we define a Majorana spinor to be a Dirac spinor $\Psi$ that satisfies the following reality condition:\,\footnote{We ignore here a possible phase factor $\alpha$ that does not seem to play an important role in the present discussion.}
\begin{equation}
\Psi^* =  B\Psi\,, 
\end{equation}
where the matrix $B$ is defined in eq.~\eqref{B}.
Assuming that a Majorana condition can be defined, $B$ must obey the relation
\begin{equation}\label{B1}
B^\star B = \epsilon\eta \mathds{1} =  \mathds{1} \qquad \qquad \Rightarrow \qquad \qquad \epsilon \eta = 1 \,.
\end{equation}
where the two numbers $\epsilon=\pm 1$ and $\eta = \pm 1$ determine the properties \eqref{eq:epsetaCmat} of the charge conjugation matrix $C$. The condition \eqref{B1} further restricts the possible values of $\epsilon$ and $\eta$ beyond the ones following from the counting argument mentioned in Appendix A. In particular, it is found that the possible values of $\epsilon$ and $\eta $, for those dimensions $D$ in which a Majorana condition can be defined, are restricted as follows:
\vskip .5truecm
\begin{center}
\begin{tabular}{|c|c|}
\hline
Dimension & $(\epsilon,\eta)$ \\
\hline
\hline
$2,10$&$(\pm 1, \pm 1)$ \\
$3,11$&$(+1,+1)$ \\
$4$&$(+1,+1)$  \\
$8$&$(-1,-1)$ \\
$9$&$(-1,-1)$ \\
%$D=10$&$\eta = \pm 1$\\
%$D=11$&$\eta=+1$\\
\hline
\end{tabular}
\end{center}
 {\footnotesize Table 1\ \  This table indicates for which dimensions $D \le 11$ and for which values of $(\epsilon,\eta)$ a Majorana condition can be defined.  }

\vskip .2truecm

The matrix $B$ can also be used to express the complex conjugate of a gamma-matrix  in terms of the original gamma-matrix as follows:
\begin{equation}
\big(\Gamma^{\hat A}\big)^\star = \eta B \Gamma^{\hat A} B^{-1}\,.
\end{equation}
This relation enables us to discuss the consistency condition between the Carroll projectors $P_\pm(p)$  and the Majorana condition for different values of $D$ and $p$. Consistency means that, if $\Psi$ is Majorana, the projected spinors $\Psi_\pm$, given in \eqref{eq:projspinorsp}, are Majorana too, i.e. 
 \begin{equation}
 \Psi_\pm^\star = B\Psi_\pm \,, \qquad \qquad \text{if} \ \ \Psi^\star = B \Psi \,.
 \end{equation}
For general $D$ and $p$, this compatibility condition leads to the following requirement:
\begin{equation}
(-)^\beta \eta^{p+1} = +1 \,,
\end{equation}
with $\beta$ given in eq.~\eqref{beta}. From this we deduce that we can define a Carroll fermion that is Majorana for the values of $p\le D-2$ 
and $\eta=\pm 1$ given in Table 2.
\vskip .5truecm

\begin{center}
\begin{tabular}{|c|c|}
\hline
$p=0$ mod 4&$\eta = -1$\\
$p=1$ mod 4&$\eta = \pm 1$\\
$p=2$ mod 4&$\eta = +1$\\
$p=3$ mod 4&no solution\\
\hline
\end{tabular}
\end{center}
 {\footnotesize Table 2.\ \  This table indicates for which values of $\eta$ we have a $p$-brane Carroll fermion that is Majorana.}
\vskip .2truecm

Combining Tables 1 and 2 we find  $p$-brane Carroll fermions that are Majorana in dimensions $D=3, 4, 8, 9$ and $11$ for the values of $p$  given in Table 3. Note that in the even dimensions  $D = 4$ or $D=8$, only one of two possible signs for $\eta$ leads to Majorana spinors. For this reason, we have indicated these cases as ${\rm M}^\eta$ in Table 3, where $\eta= \pm 1$ is the value that should be used. In these same dimensions  $D=4,8$ (i.e.~$D/2$ even), a Majorana spinor $\Psi_{\rm M}$ can be expressed in terms of a chiral spinor $\Psi_{\rm L}$ via the following relation:
\begin{equation}
\Psi_M = \Psi_{\rm L} + B^\star (\Psi_{\rm L})^\star\,. %\hskip 1.5truecm \Psi_{\rm L} = \frac{1}{2}\big(\mathds{1} + \Gamma_\star\big)\Psi_{\rm M}\,.
\end{equation}
However, the chiral spinor $\Psi_{\rm L}$ and the Majorana spinor $\Psi_{\rm M}$ are inequivalent and they should therefore be considered separately for the sake of the classification in Table 3. Indeed, as can be seen from Table 3, consistency with $p$-brane Carroll projections leads to different values of $p$. 

As in our discussion of Weyl spinors (see the remarks below eq. \eqref{eq:LRWeylspinors}), we have left out the cases $D=2$ and $10$, since in these dimensions the Majorana condition can be combined with a Weyl projection, to yield irreducible Majorana-Weyl spinors. We turn to their consistency with $p$-brane Carroll projections next.

\paragraph{Majorana-Weyl:\ MW}

In dimensions $D=2$ and $10$, a left-handed Majorana-Weyl spinor $\Psi_{\rm MW}$ can be defined by applying $P_L$, given in \eqref{eq:Weylprojs}, on a Majorana spinor $\Psi_{\rm M}$:
\begin{equation}
\Psi_{\rm MW} \equiv \frac{1}{2}\big(\mathds{1} + \Gamma_\star\big)\Psi_{\rm M}\,.
\end{equation}
A right-handed Majorana-Weyl spinor is defined similarly, by applying $P_R$. Using that for $D$ even, we have
\begin{equation}
\big(\Gamma_\star\big)^\star = (-)^{D/2+1}B\Gamma_\star B^{-1}\,,
\end{equation}
one can show that $\Psi_{\rm MW}$ satisfies the Majorana reality condition
\begin{equation}
\Psi_{\rm MW}^\star = B\Psi_{\rm MW}
\end{equation}
at the same time as it obeys the Weyl condition.

A Carroll projected MW spinor can now be defined as
\begin{equation}
\Psi_{{\rm MW}+} \equiv  P_+(p)P_{\rm L}\Psi_{\rm M}  = 
\frac{1}{4}\big(\mathds{1} + i^\beta\Gamma^{01\cdots p}\big)\big( \mathds{1} + \Gamma_\star\big)\Psi_{\rm M}\,.
\end{equation}
Since the two projection operators must commute, we should only consider odd $p$ which leaves us with $D=10$. One may now verify that the projected spinor $\Psi_{{\rm MW}+}$ satisfies the reality condition
\begin{equation}
\big(\Psi_{{\rm MW}+}\big)^* = B \Psi_{{\rm MW}+} \,,
\end{equation}
provided that $\beta=0$. For $D=10$, this picks out $p=1,5$ as allowed values for $p$, see Table 3.

\paragraph{Symplectic Majorana: \ SM }

So far, we only considered those dimensions for which eq.~\eqref{B1} is valid, i.e., $B^\star B = \mathds{1}$. This excludes the cases $D=5,6,7$ where $B^\star B = -\mathds{1}$. However, we can compensate for this minus sign by considering {\sl two} Dirac spinors $\Psi_1$ and $\Psi_2$ and imposing the following so-called Symplectic Majorana (SM) condition:
\begin{equation}\label{SMcondition}
\Psi_1^\star = B\Psi_2\hskip 1.5truecm {\rm and}\hskip 1.5truecm \Psi_2^\star = -B\Psi_1\,.
\end{equation}
For $D=5,7$, consistency of the Symplectic Majorana condition with $p$-brane Carroll projections leads to the constraint $(-1)^\beta \eta^{p+1} = 1$. For $D=5$, where $\eta = -1$, this  leaves only $p=0,1$, while for $D=7$, where $\eta = 1$, only the cases $p=1,2,5$ are  allowed. The case $D=6$ is special, since it allows for the imposition of an additional chirality condition, leading to a Symplectic Majorana-Weyl condition, which we discuss below.

\paragraph{Symplectic Majorana-Weyl:\ SMW}

For $D=6$, with $p$ odd, one may impose an additional chirality condition and define a Carroll projected Symplectic Majorana-Weyl (SMW) spinor by 
\begin{equation}
\Psi_{{\rm SMW}+,n} \equiv  \frac{1}{4}\big(\mathds{1} + i^\beta\Gamma^{01\cdots p}\big)\big( \mathds{1} + \Gamma_\star\big)\Psi_{\rm SM,n}\,,\hskip 1truecm n=1,2\,,
\end{equation}
that satisfies the following reality condition
\begin{equation}
\big(\Psi_{{\rm SMW}+,1}\big)^*  = B \Psi_{{\rm SMW}+,2}\hskip 1truecm {\rm and}\hskip 1truecm 
\big(\Psi_{{\rm SMW}+,2}\big)^*  = -B \Psi_{{\rm SMW}+,1} \,,
\end{equation}
provided that $\beta=0$. This leaves us only with $p=1$, see Table 3.

This finishes our discussion of Carroll fermions with minimal supersymmetry for different values of $D$ and $p$. In the next section, we will discuss two examples of Carroll multiplets with minimal supersymmetry, namely the 10D vector multiplet with  $(D,p) = (10,1)$ and the 4D Wess-Zumino multiplet with $(D,p) = (4,1)$. In section \ref{sec:extsusy}, we will go beyond the classification presented above and construct an ordinary and tachyonic particle Carroll hypermultiplet in $4D$ with ${\mathcal N}=2$ supersymmetry, whose Carroll fermions transform non-trivially under boosts.

\vskip .6truecm

\begin{center}
\begin{tabular}{|c|c|c||c|c|c|c|c|c|c|c|c|c|}
\hline
Dim. & Spinor & $N$ & \multicolumn{10}{c|}{$p$} \\
\hline
\hline
$2$&${\rm MW}$&1&$\phantom{p}$&$\phantom{p}$&$\phantom{p}$&$\phantom{p}$&$\phantom{p}$&$\phantom{p}$&$\phantom{p}$&$\phantom{p}$&$\phantom{p}$&$\phantom{p}$\\
\hline
$3$&${\rm M}$&2&&$1$&&&&&&&&\\
\hline
$4$&${\rm M}^+$&4&&$1$&$2$&&&&&&&\\
\cline{2-13}
&${\rm L\ or\ R}$&4&&$1$&&&&&&&&\\
\hline
$5$&${\rm D}$&8&$0$&$1$&$2$&$3$&&&&&&\\
\cline{2-13}
&${\rm SM}$&8&0&1&&&&&&&&\\
\hline
$6$&${\rm SMW}$&8&&$1$&&&&&&&&\\
\hline
&${\rm L\ or\ R}$&8&&$1$&&$3$&&&&&&\\
\hline
$7$&${\rm D}$&16&$0$&$1$&$2$&$3$&$4$&$5$&&&&\\
\cline{2-13}
&${\rm SM}$&16&&1&2&&&5&&&&\\
\hline
$8$&${\rm M}^-$&16&$0$&$1$&&&$4$&$5$&&&&\\
\cline{2-13}
&${\rm L\ or\ R}$&16& &$1$&&$3$& &$5$&&&&\\
\hline
$9$&${\rm M}$&16&$0$&$1$&&&$4$&$5$&&&&\\
\hline
$10$&${\rm MW}$&16&&$1$&&&&$5$&&&&\\
\hline
$11$&${\rm M}$&32&&$1$&$2$&&&$5$&$6$&&&$9$\\
\hline
\end{tabular}\label{Table_Carroll_Fermions_D}
\end{center}
{\footnotesize Table 3.\ \ This table indicates the existence of  Carroll  fermions for different values of $D$ and $p$ with $\mathcal{N}=1$ supersymmetry. The column `Spinor' indicates the irreducibility condition while the column `$N$' gives the independent real components of an irreducible spinor. The upper index in ${\rm M}^\pm$ indicates that the value of $\eta$ is given by $\eta = \pm 1.$}

\vskip .5truecm

%%%%%%%%%%%%%%%%%%%%%%%%%%%%%%%%%%%%%%%%%%%%%%%%%%%%%%%%%%%%%%%%%%%%%%%%%%%%%%%%%%%%%%%%%%%%%%%%%%%%%%%%%%%%%%%%%%%%%%%%%%%%%%%%%%%%%%%%%%%%%%%%%%%%%%%%%%%%%%%%%%%%%%%%%%%%%%%%%%%%%%%%%%%%%%%%%%%%

\section{Applications: String Carroll Limits in $\mathcal{N}=1$ Susy}  \label{sec:Nis1examples}

We begin our discussion of Carroll supersymmetry, by giving examples in the context of \emph{minimal supersymmetry}. In particular, we shall consider the $D=4$ Wess-Zumino and $D=10$ vector multiplets. As can be seen from Table 3, the smallest value of $p$ for which an irreducible spinor exists in both $D=4$ and $D=10$ is $p=1$. Therefore, in what follows, we shall focus on the \emph{string Carroll limit} of the $D=4$ Wess-Zumino and $D=10$ vector multiplets.

\subsection{The string $D=4$ Wess-Zumino multiplet} \label{ssec:stringWZ}

First, we distinguish between the \emph{massless} and \emph{massive} $D=4$ Wess-Zumino multiplets, which we discuss separately. As we shall see, the massless multiplet admits a well-defined string Carroll limit, whereas the massive one does not.  

\vskip .3truecm

\noindent {\bf Massless multiplet}.\ \ \ The field content of the off-shell Wess-Zumino multiplet is given by a dynamical complex scalar $Z$, an auxiliary complex scalar $F$ and a Majorana fermion $\Psi$, whose left- and right-handed parts will be denoted by $\Psi_L$ and $\Psi_R$:
\begin{align}
    \Psi_L \equiv P_L \Psi = \frac12 \left(\mathbb{1} + \Gamma_\star\right) \Psi \,, \qquad \qquad \Psi_R \equiv P_R \Psi =  \frac12 \left(\mathbb{1} - \Gamma_\star\right) \Psi \,.
\end{align}
The action for a massless Wess-Zumino multiplet is 
\begin{align}
    \label{eq:SWZ2nd}
    S_{\text{WZ massless}} = \int \rmd^4 X \, \left[-\partial^{\hat{A}} Z \partial_{\hat{A}} \bar{Z} - \bar{\Psi} \Gamma^{\hat{A}} \partial_{\hat{A}} \Psi_L + F \bar{F} \right] \, .
\end{align}
This action is invariant under the supersymmetry transformations,
\begin{alignat}{2}
    \label{eq:QWZ2nd}
    \delta Z &= \frac{1}{\sqrt{2}} \bar{\epsilon} \Psi_L \,, \qquad & \delta \bar{Z} &= \frac{1}{\sqrt{2}} \bar{\epsilon} \Psi_R \,, \nonumber \\
    \delta F &= \frac{1}{\sqrt{2}} \bar{\epsilon} \Gamma^{\hat{A}} \partial_{\hat{A}} \Psi_L \,, \qquad & \delta \bar{F} &= \frac{1}{\sqrt{2}} \bar{\epsilon} \Gamma^{\hat{A}} \partial_{\hat{A}} \Psi_R \,, \nonumber \\
    \delta\Psi_L &= \frac{1}{\sqrt{2}} \left(\Gamma^{\hat{A}} \partial_{\hat{A}} Z P_R \epsilon + F P_L \epsilon \right) \,, \qquad & \delta \Psi_R &= \frac{1}{\sqrt{2}} \left(\Gamma^{\hat{A}} \partial_{\hat{A}} \bar{Z} P_L \epsilon + \bar{F} P_R \epsilon  \right) \,,
\end{alignat}
where the supersymmetry parameter $\epsilon$ is a Majorana spinor and in the right-hand column we have given the supersymmetry rules of the complex conjugate multiplet $(\bar{Z}, \bar{F}, \Psi_R)$.

Decomposing $\hat A= (A,a)$, we redefine the fields, supersymmetry parameter and coordinates with a rescaling parameter $\omega$ as follows:\,\footnote{The notation $\Psi_{L\pm}$, $\Psi_{R \pm}$ is unambiguous, since the chirality projectors $\tfrac12 \left(\mathds{1} \pm \Gamma_{\star}\right)$ commute with the Carroll projectors $\tfrac12 \left(\mathds{1} \pm \Gamma^{01}\right)$.}
\begin{alignat}{4}\label{resc_WZ_string}
Z &= z \,, \qquad & \bar{Z} &= \bar{z} \,, \qquad & F &= f \,, \qquad & \bar{F} &= \bar{f} \,, \nonumber \\
\Psi_{L +} &= \omega^{1/2} \psi_{L +} \,, \qquad & \Psi_{L -} &= \omega^{-1/2} \psi_{L -} \,, \qquad & \Psi_{R +} &= \omega^{1/2} \psi_{R +} \,, \qquad & \Psi_{R -} &= \omega^{-1/2} \psi_{R -} \,, \nonumber \\
\epsilon_+ &= \omega^{-3/2} \varepsilon_+ \,, \qquad & \epsilon_- &= \omega^{-1/2} \varepsilon_- \,, \qquad & X^{A} &= \omega^{-1} x^{A} \,, \qquad & X^{a} &= x^{a} \,,
\end{alignat}
where $\pm$ means that we applied the string Carroll projector \eqref{kappa} with $p=1$. 
Using these redefinitions in the action \eqref{eq:SWZ2nd}, and taking the $\omega \rightarrow \infty$ limit, by retaining only the terms at leading order in $\omega$, one ends up with
\begin{align}\label{Carroll_WZ_massless}
    S_{\text{Carroll WZ massless}} &= \int \rmd^4 x \, \left[-\partial^{A} z \partial_{A} \bar{z} - \bar{\psi}_{+} \Gamma^{A} \partial_{A} \psi_{L+} \right] \,.
\end{align}
Here and in the following, the subscript $\pm$ on the conjugate of a spinor means that it is the conjugate of its $\pm$ Carroll projection, e.g.,
\begin{align}
    \bar{\psi}_{\pm} \equiv \overline{\left(\psi_{\pm}\right)} \,.
\end{align}
By applying the same procedure to the supersymmetry rules \eqref{eq:QWZ2nd}, we obtain
\begin{align}
    \label{eq:QCarrWZ2nd}
    \delta z &= \frac{1}{\sqrt{2}} \bar{\varepsilon}_- \psi_{L +} \,, \nonumber \\
    \delta f &= \frac{1}{\sqrt{2}} \bar{\varepsilon}_+ \Gamma^{A} \partial_{A} \psi_{L +} + \frac{1}{\sqrt{2}} \bar{\varepsilon}_{-} \Gamma^{A} \partial_{A} \psi_{L-} + \frac{1}{\sqrt{2}} \bar{\varepsilon}_- \Gamma^{a} \partial_{a} \psi_{L+} \,, \nonumber \\
    \delta \psi_{L+} &= \frac{1}{\sqrt{2}} \Gamma^{A} \partial_{A} z P_R \varepsilon_- \,, \nonumber \\
    \delta \psi_{L-} &= \frac{1}{\sqrt{2}} \Gamma^{A} \partial_{A} z P_R \varepsilon_+ + \frac{1}{\sqrt{2}} \Gamma^{a} \partial_{a} z P_R \varepsilon_- + \frac{1}{\sqrt{2}} f P_L \varepsilon_- \,.
\end{align}
 The fields $(z, f, \psi_{L+}, \psi_{L-})$ transform  under SO$(1,1)$ longitudinal Lorentz transformations (with parameter $\lambda^{AB}$), SO$(2)$ transverse rotations (with parameter $\lambda^{ab}$) and Carrollian boosts (with parameter $\lambda^{Aa}$), as given in Appendix B. 
One thus sees that $(z, \psi_{L+})$ constitutes a submultiplet of the reducible indecomposable multiplet $(z,f,\psi_{L+}, \psi_{L-})$. This is consistent with the  fact that under Carroll boosts the different fields and  supersymmetry parameters transform according to the following schematic sequence:
\begin{equation}
(f, \psi_{L-},\varepsilon_+) \to (z, \psi_{L+}, \varepsilon_-) \to 0\,.
\end{equation}

Next, we study the algebra of field transformations. First, one may verify that the commutators of the Carroll  boost with the supersymmetry transformations are given by
\begin{align}
    \left[\delta(\lambda^{Aa}), \delta(\varepsilon_+)\right] &= 0 \,,  \qquad \qquad \left[\delta(\lambda^{Aa}), \delta(\varepsilon_-)\right] = \delta\left(\varepsilon_+ = \frac12 \lambda^{Aa} \Gamma_{Aa} \varepsilon_-\right) \,.
\end{align}
Then, the commutator of two supersymmetry transformations acting on the bosonic fields $z$ and $f$ gives
\begin{align}\label{susy_WZ_bose}
    \left[\delta (\varepsilon_1), \delta (\varepsilon_2)\right] z &= \frac12 \bar{\varepsilon}_{-2} \Gamma^{A} \varepsilon_{-1} \partial_{A} z \,, \qquad \qquad \left[\delta (\varepsilon_1), \delta (\varepsilon_2)\right] f = \frac12 \bar{\varepsilon}_{-2} \Gamma^{A} \varepsilon_{-1} \partial_{A} f \,, 
\end{align}
whereas on the fermions $\psi_{L+}$ and $\psi_{L-}$ one gets\,\footnote{The details of this calculation can be found in Appendix \ref{App:commutators_susy}.}
\begin{subequations}\label{susy_WZ_fermi}
    \begin{align}
    \left[\delta(\varepsilon_1),\delta(\varepsilon_2)\right] \psi_{L+} &= \frac12 \bar{\varepsilon}_{-2} \Gamma^{A} \varepsilon_{-1} \partial_{A} \psi_{L+} \,,\\
    \left[\delta(\varepsilon_1),\delta(\varepsilon_2)\right] \psi_{L-} &= \frac12 \bar{\varepsilon}_{-2} \Gamma^{A} \varepsilon_{-1} \partial_{A} \psi_{L-} \,.
\end{align}
\end{subequations}
One thus sees that the superalgebra closes off-shell on a longitudinal translation with parameter $\xi^{A} = \tfrac12 \bar{\varepsilon}_{-2} \Gamma^{A} \varepsilon_{-1}$, defining what we call a \emph{longitudinal superalgebra}.

The action \eqref{Carroll_WZ_massless} in the Carroll limit exhibits missing fields, namely $f$ and $\psi_{L-}$, and therefore missing equations of motion for these fields. These missing equations can be easily obtained by taking the limit of the relativistic equations of motion, and retaining the leading term of them. This gives us, 
\begin{subequations}
    \begin{align}
    \label{eq:z}
        \partial^A \partial_A z &= 0 \, , \\
        \label{eq:f}
        f &= 0 \, , \\
        \label{eq:psi_-}
        \Gamma^A \partial_A \psi_{L-} + \Gamma^a \partial_a \psi_{L+} &= 0 \, , \\
        \label{eq:psi_+}
        \Gamma^A \partial_A \psi_{L+} &=0 \, . 
    \end{align}
\end{subequations}
Equations \eqref{eq:z} and \eqref{eq:psi_+} can be derived by varying the Carroll action \eqref{Carroll_WZ_massless}, however equations \eqref{eq:f} and \eqref{eq:psi_-} do not follow from it. 

It is interesting to note that $\varepsilon_+$ does not appear in the supersymmetry algebra \eqref{susy_WZ_bose} and \eqref{susy_WZ_fermi}. However, it does appear when acting with a supersymmetry transformation on the missing equations of motion. For example, the supersymmetry variation of \eqref{eq:f} produces eq. \eqref{eq:psi_-} multiplied by $\varepsilon_-$ plus eq. \eqref{eq:psi_+} multiplied by $\varepsilon_+$. 

\paragraph{Massive multiplet.} Having discussed the string Carroll limit of the massless chiral multiplet, it is natural to ask whether a mass term can be added. As we shall see in the following discussion, this leads to an inconsistency intrinsically related to the use of a string projector. In section 4, however, we shall show that this inconsistency does not arise when the particle projector is used in combination with an $\mathcal{N}=2$ extended supersymmetry.

The action for a massive 4$D$ Wess-Zumino multiplet is given by 
\begin{align}
    \label{WZ_with_mass}
    S_{\text{WZ massive}} = \int \rmd^4 X \, \left[-\partial^{\hat{A}} Z \partial_{\hat{A}} \bar{Z} - \bar{\Psi} \Gamma^{\hat{A}} \partial_{\hat{A}} \Psi_L + F \bar{F}  +  \left(M FZ - \frac{M}{2} \bar{\Psi} \Psi_L + \text{h.c.} \right) \right] \,,
\end{align}
where $M$ is a real mass parameter. The Carroll rescaling of fields and coordinates is given in \eqref{resc_WZ_string}, and in order to retain the mass term after taking the limit, we are required to rescale the mass parameter as, 
\begin{eqnarray}\label{WZ_mass_resc}
    M = \omega^2 m \, . 
\end{eqnarray}
Then, after taking the string Carroll limit, the action becomes
\begin{align}\label{WZ_with_mass_Carroll}
\notag
    S_{\text{Carroll WZ massive}} &= \int \rmd^4 x \, \bigg[-\partial^{A} z \partial_{A} \bar{z} - \bar{\psi}_{+} \Gamma^{A} \partial_{A} \psi_{L+} \\
    &\hspace{1cm}+ \left(m fz - \frac{m}{2} \bar{\psi}_{+} \psi_{L-} - \frac{m}{2} \bar{\psi}_{-} \psi_{L+} + \text{h.c.} \right) \bigg] \,. 
\end{align}
This action is invariant under the same supersymmetry transformation rules given in \eqref{eq:QCarrWZ2nd}, as for the massless Wess-Zumino multiplet.

Nevertheless, we encounter a problem with this procedure. The mass terms act as Lagrange multiplier terms, that impose a set of constraints that force all dynamical fields to vanish. The same conclusion can be reached by taking the Carroll limit of the relativistic equations of motion and retaining only the leading-order terms. The underlying reason for this result lies in the use of a string projector. Indeed, the kinetic term couples spinors of the same chirality, whereas the mass term couples spinors of opposite chirality. Since $\psi_-$ drops out of the kinetic term in the Carroll limit, retaining a mass term requires introducing $\psi_-$ as a Lagrange multiplier.

We therefore conclude that the mass term is incompatible with the string Carroll limit of the Wess-Zumino multiplet.

%%%%%%%%%%%%%%%%%%%%%%%%%%%%%%%%%%%%%%%%%%%%%%%%%%%%%%%%%%%%%%%%%%%%%%%%%%%%%%%%%%%%%%%%%%%%%%%%%%%%%%%%%%%%%%%%%%%%%%%%%%%%%%%%%%%%%%%%%%%%%%%%%%%%%%%%%%%%%%%%%%%%%%%%%%%%%%%%%%%%%%%%%%%%%%%%%%%%%%%%%%%%%%%%%%%%%%%%%%%%%%%%%%%%%%%%%%%%%%%%%%%%%%%%%%%%%%%%%%%%%%%%%%%%%%%%%%%%%%%%%%%%%%%%%%%%%%%%%%%%%%%%%%%%%%%%%%%%%%%%%%%%%%%%

\subsection{The string $D=10$ vector multiplet}

We now move on to a second example of a string Carroll multiplet with minimal supersymmetry. We consider the $D=10$ vector multiplet, whose action is
\begin{eqnarray}\label{action10}
    S = \frac{1}{g^2} \int \dd^{10} X \left( -\frac{1}{4} F_{\hat{A}\hat{B}} F^{\hat{A}\hat{B}} - \bar{\Psi} \Gamma^{\hat{A}} \partial_{\hat{A}} \Psi \right) \, . 
\end{eqnarray}
Here, $A_{\hat{A}}$ is a U$(1)$ gauge field, $F_{\hat{A}\hat{B}} = 2 \partial_{[\hat{A}} A_{\hat{B}]}$ its field strength and $\Psi$ is a right-handed Majorana-Weyl fermion, i.e., $\Gamma_* \Psi = - \Psi$. The action \eqref{action10} is invariant under the supersymmetry and gauge transformations, which act on the fields as
    \begin{align}\label{susy10}
        \delta A_{\hat{A}} = \bar{\epsilon} \Gamma_{\hat{A}} \Psi +\partial_{\hat A}\Theta\, , \qquad\qquad
        \delta \Psi = - \frac{1}{4} F_{\hat{A}\hat{B}} \Gamma^{\hat{A}\hat{B}} \epsilon \, , 
    \end{align}
where $\Theta$ is the U$(1)$ gauge parameter and the supersymmetry parameter $\epsilon$ is a right-handed Majorana-Weyl spinor.

To define the string Carroll limit we decompose the flat Lorentz index $\hat A$ as $\hat A = (A,a)$ and rescale the decomposed coordinates, fields and supersymmetry parameters as
\begin{subequations}
    \begin{align}
       X^A &= \frac{x^A}{\omega} \, , &X^a &= x^a \, ,  &A_{A} &= \omega^{-1} a_A \, , &  A_a &= \omega^{-2} a_a \, , \\
       \Psi_+ &= \omega^{-1/2} \psi_+ \, , & \Psi_-&= \omega^{-3/2}\psi_- \, ,  & \epsilon_+ &= \omega^{-1/2} \varepsilon_+ \, , & \epsilon_- &= \omega^{-3/2} \varepsilon_- \, ,
    \end{align}
\end{subequations}
with $\omega$ a dimensionless contraction parameter. We furthermore rescale the $U(1)$ gauge parameter as $\Theta = \omega^{-2}\theta$. 
Substituting the above rescalings into the action \eqref{action10} and transformation rules \eqref{susy10} we obtain in the limit $\omega\to \infty$ the following string Carroll matter action:\,\footnote{We have ignored here an overall factor of $\omega^2$ that can be absorbed by making the additional rescaling $g =\omega^{-1}g_{\rm C}.$}
\begin{eqnarray}\label{actionNR10}
    S = \frac{1}{g^2} \int \dd^{10} x \left( -\frac{1}{4} f_{AB} f^{AB} - \bar{\psi}_+ \Gamma^{A} \partial_{A} \psi_+ \right) \, , 
\end{eqnarray}
together with the following supersymmetry and gauge transformation rules:
\begin{subequations}
    \begin{align}
        \delta a_{A} &= \bar{\varepsilon}_+ \Gamma_{A} \psi_+  +\partial_A\theta\, , \\
        \delta a_{a} &= \bar{\varepsilon}_+ \Gamma_{a} \psi_- + \bar{\varepsilon}_- \Gamma_{a} \psi_+ + \partial_a\theta\, , \\
        \delta \psi_+ &= - \frac{1}{4} f_{AB} \Gamma^{AB} \varepsilon_+ \, , \\
        \delta \psi_- &= - \frac{1}{4} f_{AB} \Gamma^{AB} \varepsilon_- - \frac{1}{2} f_{Ab} \Gamma^{Ab} \varepsilon_+ \, .
    \end{align}
\end{subequations}
Here, the field strengths $f_{AB}$ and $f_{Aa}$ are defined as:
\begin{align}
f_{AB} \equiv 2 \partial_{[A} a_{B]} \,, \qquad \qquad \qquad f_{Aa} \equiv \partial_A a_a - \partial_a a_A \,.
\end{align}

We note that the Carroll action \eqref{actionNR10} only contains the fields $(a_A,\psi_+)$. The other fields $a_a,\psi_-$ are missing. The action is invariant under half of the supersymmetries with parameter $\varepsilon_+$. This is consistent with the fact that fields and supersymmetry parameters transform under Carroll boosts accordingly to the schematic sequence:
\begin{eqnarray}
    (a_a, \psi_-,\varepsilon_-) \to (a_A, \psi_+, \varepsilon_+) \to 0 \, . 
\end{eqnarray}

Similarly to the Wess-Zumino multiplet, taking the string Carroll limit of the action thus leaves us with missing fields and therefore missing equations of motion. These missing equations are easily recovered by taking the string Carroll limit of the relativistic equations of motion corresponding to the action \eqref{action10}, instead of the Carroll action itself. In this way, we obtain the following set of equations:
\begin{subequations}
    \begin{align}
     \label{F_action}
        \partial^A f_{AB} &= 0 \, , \\
    \label{Psi_action}
        \Gamma^A \partial_A \psi_+ &= 0 \, , \\
    \label{F_NO_action}
        \partial^A f_{Ab} &= 0 \, , \\
    \label{Psi_NO_action}
        \Gamma^A \partial_A \psi_- + \Gamma^a \partial_a \psi_+ &= 0 \, .
      \end{align}
\end{subequations}
Equations  \eqref{F_action} and \eqref{Psi_action} follow from the action \eqref{actionNR10}, instead equations \eqref{F_NO_action}  and \eqref{Psi_NO_action} do not. These  latter two equations are not Carroll boost-invariant by themselves but, instead, transform under boosts into the first two equations.

Referring to Appendix \ref{App:commutators_susy} for details of its computation on $\psi_{\pm}$, we note that the commutator algebra of two supersymmetries is given by: 
\begin{subequations}\label{commutator_susy_vector}
\begin{align}
    \left[\delta_1, \delta_2\right] a_A &= \bar{\varepsilon}_{+2} \Gamma^B \varepsilon_{+1} \, \partial_B a_A - \partial_A \left(\bar{\varepsilon}_{+2} \Gamma^B \varepsilon_{+1} a_B\right) \,, \\
    \left[\delta_1, \delta_2\right] a_a &= \bar{\varepsilon}_{+2} \Gamma^A \varepsilon_{+1} \, \partial_A a_a - \partial_a \left(\bar{\varepsilon}_{+2} \Gamma^A \varepsilon_{+1} a_A\right) \,, \\
    \left[\delta_1, \delta_2\right] \psi_+ &= \bar{\varepsilon}_{+2} \Gamma^{A} \varepsilon_{+1} \partial_A \psi_+ + \text{e.o.m. terms} \,, \label{eq:vectmultcomm1} \\
    \left[\delta_1, \delta_2\right] \psi_- &= \bar{\varepsilon}_{+2} \Gamma^A \varepsilon_{+1} \partial_A \psi_- + \text{e.o.m. terms} \,, \label{eq:vectmultcomm2}
\end{align}
\end{subequations}
where ``e.o.m. terms" denotes equation of motion terms that vanish on-shell. Note that only the equation of motion \eqref{Psi_action} is needed to set these terms to zero. In particular, requiring on-shell closure of the superalgebra does not allow us to infer the equation of motion of $\psi_{-}$. One sees that the above commutators close on-shell on the full multiplet $(a_A, a_a, \psi_+, \psi_-)$ onto a longitudinal translation with parameter $\xi^A = \bar{\varepsilon}_{+2} \Gamma^{A} \varepsilon_{+1}$ and a gauge transformation with parameter $\theta = - \bar{\varepsilon}_{+2} \Gamma^{A} \varepsilon_{+1} a_{A}$. We thus again find a longitudinal superalgebra, consistent with the algebraic result that we will derive in the next subsection \ref{sec:algebra}. The algebra \eqref{commutator_susy_vector} contains only the boost-invariant parameter $\varepsilon_+$. The other parameter, i.e. $\varepsilon_-$, is only needed to transform different equations of motion into each other, similarly to what happens for the WZ multiplet.

%%%%%%%%%%%%%%%%%%%%%%%%%%%%%%%%%%%%%%%%%%%%%%%%%%%%%%%%%%%%%%%%%%%%%%%%%%%%%%%%%%%%%%%%%%%%%%%%%%%%%%%%%%%%%%%%%%%%%%%%

\subsection{The string Carroll contraction of the superalgebra}
\label{sec:algebra}

In both the Wess-Zumino and vector multiplets, we saw that the string Carroll limit leads to a supersymmetry algebra that closes on longitudinal translations, which we referred to as a ``longitudinal superalgebra''. In this section, we provide an algebraic reasoning behind this result. For definiteness, we show that the string Carroll contraction of the $D=4$, $\mathcal{N}=1$ Poincar\'e superalgebra can only give rise to a longitudinal superalgebra. However, as we will comment at the end, the argument can be generalised.

Let us start from the $D=4$, $\mathcal{N}=1$ Poincar\'e superalgebra, that consists of Lorentz transformation generators $J_{\hat{A}\hat{B}}$, translations $\text{P}_{\hat{A}}$ and 4 real supercharges that are collected in a Majorana spinor $Q$: 
\begin{subequations}
	\begin{align}\label{N=1_superPoincare_bosonic}
[J_{\hat{A}\hat{B}}, J_{\hat{C}\hat{D}}] &= 2 \eta_{\hat{A} [\hat{C}} J_{\hat{D}]\hat{B}} - 2 \eta_{\hat{B} [\hat{C}} J_{\hat{D}]\hat{A}} \, , &
[J_{\hat{A}\hat{B}}, \text{P}_{\hat{C}}] &= 2 \eta_{\hat{C} [\hat{B}} \text{P}_{\hat{A}]} \, , \\
[J_{\hat{A}\hat{B}}, Q] &= - \frac{1}{2} \Gamma_{\hat{A}\hat{B}} Q \, , &
\{Q, \bar{Q} \} &= \Gamma^{\hat{A}} \text{P}_{\hat{A}} \, . 
	\end{align}
\end{subequations}
Introducing Carroll projected supercharges, these commutators read 
\begin{subequations}
	\begin{align}\label{QQ_P_A}
\{ Q_{\pm} , \bar{Q}_{\pm} \} &= P_{\pm}(1) \Gamma^A \text{P}_A \, , \\
\label{QQ_P_a}
\{ Q_{\pm} , \bar{Q}_{\mp} \} &= P_{\pm}(1) \Gamma^a \text{P}_a \, , \\
\label{J_AB_Q}
[J_{AB}, Q_{\pm}] &= - \frac{1}{2} \Gamma_{AB} Q_{\pm} \, , \\
\label{J_Aa_Q}
[J_{Aa}, Q_{\pm}] &= - \frac{1}{2} \Gamma_{Aa} Q_{\mp} \, , \\
\label{J_ab_Q}
[J_{ab}, Q_{\pm}] &= - \frac{1}{2} \Gamma_{ab} Q_{\pm} \, .
	\end{align}
\end{subequations}
The string Carroll contraction of the bosonic Poincar\'e subalgebra is fixed, and given by the rescaling\footnote{As the Poincar\'e algebra is invariant under an arbitrary rescaling of $\text{P}_{\hat{A}}$, sometimes in the literature this Carroll rescaling is presented differently.} 
\begin{eqnarray}\label{resc_2}
    \text{P}_A = \omega H_A \, , \qquad
    J_{Aa} = \omega C_{Aa} \, .  
\end{eqnarray}
For the supercharges, we consider the general rescaling
\begin{eqnarray}
    Q_+ = \omega^{\alpha} q_+ \, , \qquad\qquad
    Q_- = \omega^{\beta} q_- \, ,
\end{eqnarray}
with arbitrary constants $\alpha,\beta$. Demanding that the rescaled structure constants are divergence-free in the $\omega\to \infty$ limit, we obtain the following inequalities, 
\begin{subequations}
    \begin{align}
     \text{from eqn.}\  \eqref{QQ_P_A}:&         &2\alpha -1 &\geq 0  &\text{and}&   &2\beta -1 &\geq 0 \, , \label{ineqs1} \\
     \text{from eqn.}\  \eqref{QQ_P_a}:&         &\alpha+\beta &\geq 0 \,, \label{ineqs2} \\
     \text{from eqn.}\  \eqref{J_Aa_Q}:&         &\alpha-\beta +1 &\geq 0  &\text{and}&   &\beta -\alpha + 1 &\geq 0  \label{ineqs3} \, .
    \end{align}
\end{subequations}
When the equality sign occurs, the corresponding structure constant survives in the limit. We see that in order to retain the anticommutator of supercharges that closes on spatial transverse translations $\text{P}_a$, we must have $\alpha+\beta = 0$. However, this condition can never be satisfied, since $\alpha \geq \frac12$ and $\beta \geq \frac12$. This immediately shows that any string Carroll limit of the $D=4$, $\mathcal{N}=1$ Poincar\'e superalgebra can only lead to a longitudinal superalgebra with
\begin{align}
    \{q_{\pm}, \bar{q}_{\mp}\} = 0 \,.
\end{align}

In order to have a non-trivial anti-commutator between supercharges left after the limit, one of the 2 inequalities in \eqref{ineqs1} needs to be satisfied. Let us therefore without loss of generality assume that $\beta = \tfrac12$, so that $\{q_{-}, \bar{q}_{-}\}$ remains non-trivial. The remaining inequalities in \eqref{ineqs1}, \eqref{ineqs2} and \eqref{ineqs3} then reduce to
\begin{align}
    \frac12 \leq \alpha \leq \frac32 \,.
\end{align}
We can distinguish 3 cases:
\begin{itemize}
\item Case 1: $\alpha = \frac12$. In this case, the $\omega \rightarrow \infty$ limit leads to the following superalgebra:
\begin{align}
    \{q_{\pm}, \bar{q}_{\pm} \} &= P_{\pm}(1) \Gamma^{A} H_{A} \,, \qquad \qquad \qquad \qquad \qquad \{q_{\pm}, \bar{q}_{\mp}\} = 0 \,, \nonumber \\
    \left[C_{Aa}, q_{\pm}\right] &= 0 \,, \qquad \left[J_{AB}, q_{\pm}\right] = -\frac12 \Gamma_{AB}\, q_{\pm} \,, \qquad \left[J_{ab}, q_{\pm}\right] = -\frac12 \Gamma_{ab} \, q_{\pm} \,.
\end{align}
This is the case in which $Q_+$ and $Q_-$ are rescaled in the same way, so that $Q$ is rescaled as a whole, and the resulting supercharges $q_{\pm}$ (or $q = q_{+} + q_{-}$) are boost-invariant.
\item Case 2: $\frac12 < \alpha < \frac32$ (e.g., $\alpha = 1$). Here, one gets the following superalgebra in the $\omega \rightarrow \infty$ limit:
\begin{align}\label{middle_case}
    \{q_{-}, \bar{q}_{-} \} &= P_{-}(1) \Gamma^{A} H_{A} \,, \qquad \ \ \ \{q_{+}, \bar{q}_{+}\} = 0 \,, \qquad \ \ \ \{q_{\pm}, \bar{q}_{\mp}\} = 0 \,, \nonumber \\
    \left[C_{Aa}, q_{\pm}\right] &= 0 \,, \qquad \left[J_{AB}, q_{\pm}\right] = -\frac12 \Gamma_{AB}\, q_{\pm} \,, \qquad \left[J_{ab}, q_{\pm}\right] = -\frac12 \Gamma_{ab}\, q_{\pm} \,.
\end{align}
Even though the rescalings treat $Q_{+}$ and $Q_{-}$ asymmetrically, this limit still leads to supercharges $q_{+}$ and $q_{-}$ that are boost-invariant.
\item Case 3: $\alpha = \frac32$. The $\omega \rightarrow \infty$ limit now gives rise to the following superalgebra:
\begin{align}
    \{q_{-}, \bar{q}_{-} \} &= P_{-}(1) \Gamma^{A} H_{A} \,, \qquad \{q_{+}, \bar{q}_{+}\} = 0 \,, \qquad  \{q_{\pm}, \bar{q}_{\mp}\} = 0 \,, \nonumber \\
    \left[C_{Aa}, q_{+}\right] &= 0 \,, \qquad \qquad \qquad \qquad \ \ \ \, \left[C_{Aa}, q_{-}\right] = -\frac12 \Gamma_{Aa} \, q_{+} \,, \nonumber \\  \left[J_{AB}, q_{\pm}\right] &= -\frac12 \Gamma_{AB}\, q_{\pm} \,, \qquad \qquad \quad \ \ \left[J_{ab}, q_{\pm}\right] = -\frac12 \Gamma_{ab}\, q_{\pm} \,.
\end{align}
The supercharges $q_{\pm}$ are now collected in a Carroll fermion that transforms non-trivially under boosts. This case corresponds to the limit of subsection \ref{ssec:stringWZ}.
\end{itemize}

The same reasoning, that leads to the conclusion that one can only get a longitudinal superalgebra, goes through for all allowed values of $p$ in the $D=4$ and $D=10$, $\mathcal{N}=1$ Poincar\'e superalgebras. This is due to the fact the redefinitions do not act on the spinor indices. In the ten-dimensional case, the only difference is that one should use ``chiral projected'' gamma-matrices. We expect a similar argument can be made for each conventional Poincar\'e superalgebra with minimal supersymmetry.

%%%%%%%%%%%%%%%%%%%%%%%%%%%%%%%%%%%%%%%%%%%%%%%%%%%%%%%%%%%%%%%%%%%%%%%%%%%%%%%%%%%%%%%%%%%%%%%%%%%%%%%%%%%%%%%%%%%%%%%%%%%%%%%%%%%%%%%%%%%%%%%%%%%%%%%%%%%%%%%%%%%%%%%%%%%%%%%%%%%%%%%%%%%%%%%%%%%%%%%%%%%%%%%%%%%%%%%%%%%%%%%%%%%%%%%%%%%%%%%%%%%%%%%%%%%%%%%%%%%%%%%%

 \section{Extended Supersymmetry} \label{sec:extsusy}

In section \ref{sec:folspin}, we have focused on $\mathcal{N}=1$ theories and provided a classification of all $p$-brane Carroll limits, for which the projectors \eqref{kappa} are compatible with the various irreducibility conditions that can be imposed on relativistic spinors. However, the examples of section \ref{sec:Nis1examples} show that the restriction to $\mathcal{N}=1$ supersymmetry has some drawbacks. A first downside is that Carroll limits, that lead to fermions with non-trivial boost transformations, are not allowed in minimal supersymmetry for some interesting values of $p$. For instance, in $D=4$, $\mathcal{N}=1$ theories the supersymmetry parameters and matter multiplet fermions are usually described by irreducible Majorana spinors (or by their left- and right-handed Weyl projections). From Table 3, we see that one can then only take Carroll limits, that employ the projectors \eqref{kappa}, for $p=1$ or 2 and that notably there is no such particle limit of minimally supersymmetric theories in four dimensions. The examples of section \ref{sec:Nis1examples} also point to a second drawback, namely that in $\mathcal{N}=1$ theories, the Carroll limits typically yield superalgebras in which the supercharges close on longitudinal, but not on transverse, translations. Likewise, they give rise to actions that only involve longitudinal derivatives. 

In this section, we will give two examples that illustrate that the above two shortcomings can be overcome in extended supersymmetry. In subsection \ref{ssec:standardhyp}, we will consider the standard $\mathcal{N}=2$ hypermultiplet in four dimensions and show that it admits a particle Carroll limit, that uses the projectors \eqref{kappa} for $p=0$.\,\footnote{That this is possible can also be seen from the fact that the $D=4$, $\mathcal{N}=2$ hypermultiplet follows from dimensional reduction of the hypermultiplet in $D=5$ that has minimal supersymmetry. As is indicated in Table 3, one can take the particle Carroll limit of the latter.} The resulting superalgebra is electric and only closes on time translations. Moreover, applying this limit gives an action with only time derivatives and with a missing fermionic field and corresponding equation of motion, similar to what happened in the examples of section \ref{sec:Nis1examples}. To obtain a particle Carroll theory with an action that is `magnetic', i.e., that involves both time and spatial derivatives, one must start from a modified version of the standard $D=4$, $\mathcal{N}=2$ hypermultiplet. In subsection \ref{ssec:N=2_twisted}, we will start from one such modification, namely a tachyonic $D=4$, $\mathcal{N}=2$ hypermultiplet. We will show that its particle Carroll limit is well-defined and leads to a Lagrangian, whose bosonic part describes a complex doublet of magnetic Carroll scalars \cite{deBoer:2021jej, Henneaux:2021yzg,Bergshoeff:2022eog}.

\subsection{The particle $D=4$, ${\mathcal{N}=2}$ Standard Hypermultiplet} \label{ssec:standardhyp}

In this section, we will consider the particle Carroll limit of a single massive $D=4$, $\mathcal{N}=2$ hypermultiplet. Its field content consists of two complex scalars $Z^i$, where $i=1,2$, and a Dirac fermion $\Psi$.  In what follows, we will denote the complex conjugates of the two complex scalars $Z^i$ by $Z_i$, i.e., $Z_i = \left(Z^i\right)^\star$. The Lagrangian for the free hypermultiplet is then given by:
\begin{align}
    \label{eq:Lstandardhyp}
    \mathcal{L}_{\mathrm{hyp.}} &= - \frac12 \partial^{\hat{A}} Z^i \partial_{\hat{A}} Z_i - \bar{\Psi} \Gamma^{\hat{A}} \partial_{\hat{A}} \Psi + 2 M \bar{\Psi} \Psi - 2 M^2 Z^i Z_i \,.
\end{align}
The corresponding action is invariant under the following supersymmetry transformations: 
\begin{alignat}{2}
    \label{eq:susystandardhyp}
    \delta Z^i &= - \bar{\xi}^i \Psi \,, \qquad \qquad & \delta \Psi &= - \frac12 \Gamma^{\hat{A}} \partial_{\hat{A}} Z^i \xi_i - M Z^i \xi_i \,. 
\end{alignat}
Here, $\xi_i$ are the two supersymmetry parameters, whose Dirac conjugates are denoted by $\bar{\xi}^i$, i.e., $\bar{\xi}^i \equiv \rmi \left(\xi_i\right)^{\dag} \Gamma^{0}$. These supersymmetry parameters $\xi_i$ satisfy the following Symplectic Majorana condition:
\begin{align} \label{eq:symplcond}
  \rmi\, \epsilon_{ij} \bar{\xi}^j \Gamma_* = \big(\xi_i\big)^T C \qquad \qquad \Leftrightarrow \qquad \qquad \bar{\xi}^i = \rmi \, \epsilon^{ij} \big(\xi_j\big)^T C \Gamma_\star \,.
\end{align}
Although this Symplectic Majorana condition is slightly unconventional due to the presence of the matrix $\Gamma_\star$ (that is defined in \eqref{gamma5}) on the left-hand side, it does correctly make complex conjugation into an involution, i.e., $\big(\big(\xi_i\big)^*\big)^* = \xi_i$. Interestingly, this $\Gamma_\star$--matrix also ensures that the Symplectic Majorana condition \eqref{eq:symplcond} is compatible with the $P_\pm(0)$ projectors. Indeed, defining
\begin{align}
    \label{eq:xipm}
    \xi_{i \pm} = P_\pm(0) \xi_i \,, 
\end{align}
we have\,\footnote{As in the previous section, the subscript $\pm$ on the conjugate of a spinor refers to the conjugate of its $\pm$ projection, so that in particular $\bar{\xi}^i_{\pm} \equiv \rmi \left(\xi_{i\pm}\right)^\dag \Gamma^0$.} 
\begin{align}
    \rmi \, \epsilon_{ij} \bar{\xi}^{j}_{\pm} \Gamma_\star &= \rmi \, \epsilon_{ij} \left(\rmi \big(P_\pm(0) \xi_j\big)^\dag  \Gamma^0\right) \Gamma_\star = \rmi \, \epsilon_{ij} \left(\rmi \big(\xi_j\big)^\dag \Gamma^0\right) \Gamma_\star P_\mp(0) = \rmi \, \epsilon_{ij} \bar{\xi}^{j} \Gamma_\star P_{\mp}(0) \,.
\end{align}
Using this and \eqref{eq:symplcond}, we then find that $\xi_{i \pm}$ satisfy \eqref{eq:symplcond}: 
\begin{align}
    \big(\xi_{i \pm}\big)^T C &= \big(\xi_i\big)^T P_\pm(0)^T C = \big(\xi_i\big)^T C P_\mp(0) = \rmi \, \epsilon_{ij} \bar{\xi}^{j} \Gamma_\star P_\mp(0) = \rmi \, \epsilon_{ij} \bar{\xi}^{j}_{\pm} \Gamma_\star 
\end{align}
We are thus allowed to rescale $\xi_{i +}$ and $\xi_{i -}$ independently without violating the Symplectic Majorana condition, imposed on $\xi_i$. 

To take the particle Carroll limit, we split the index $\hat{A}$ into 0 and $a = 1, 2, 3$, decompose $\Psi$ into $\Psi_{\pm} = P_{\pm}(0) \Psi$ and redefine the fields, supersymmetry parameters, mass parameter $M$ and coordinates $X^{\hat{A}}$ with a parameter $\omega$ as follows:
\begin{alignat}{4} \label{eq:rescfieldsordhyp}
    X^0 &= \frac{t}{\omega} \,, \qquad & X^a &= x^a \,, \qquad & Z_i &= \omega^{-1} \, z_i \,, \qquad & M &= \omega \, m \,, \nonumber \\ \Psi_+ &= \omega^{-1/2} \, \psi_+ \,, \qquad & \Psi_- &= \omega^{-3/2} \, \psi_- \,, \qquad & \xi_{i+} &= \omega^{-1/2} \, \Xi_{i+} \,, \qquad & \xi_{i-} &= \omega^{-3/2} \, \Xi_{i-} \,.
\end{alignat}
With these rescalings, one finds that the $\omega \rightarrow \infty$ limit of the Lagrangian \eqref{eq:Lstandardhyp} is well-defined and given by:
\begin{align}
    \label{eq:LstandardhypCarr}
    \mathcal{L}_{\mathrm{el.\ Carroll\ hyp.}} &= \frac12 \partial_t z^{i} \partial_t z_{i} - \bar{\psi}_+ \Gamma^{0} \partial_t \psi_{+} + 2 m \bar{\psi}_{+} \psi_{+} - 2 m^2 z^{i} z_{i} \,.
\end{align}
The supersymmetry transformation rules \eqref{eq:susystandardhyp} also have a well-behaved limit:
\begin{subequations}\label{eq:standardhypCarrsusy}
    \begin{align}
    \delta z^i &= - \bar{\Xi}^{i}_{+} \psi_+ \,,  \\
    \delta \psi_+ &= - \frac12 \, \Gamma^{0} \, \Xi_{i+} \, \partial_t z^{i} - m \, z^{i} \, \Xi_{i+} \,, \\
    \delta \psi_- &= -\frac12 \, \Gamma^{0} \, \Xi_{i-} \, \partial_t z^i - \frac12 \, \Gamma^{a} \, \Xi_{i+} \, \partial_{a} z^{i} - m \, z^i \, \Xi_{i -} \,,  
\end{align}
\end{subequations}
and it is straightforward to check that the action with Lagrangian \eqref{eq:LstandardhypCarr} is invariant under the first two of these rules. From the supersymmetry transformations \eqref{eq:standardhypCarrsusy}, one sees that $(z^i, \psi_+, \psi_-)$ is a reducible indecomposable supermultiplet, that contains the boost-invariant fields $(z^{i}, \psi_+)$ as a submultiplet. Similar to what happened in the $\mathcal{N}=1$ examples of the previous section \ref{sec:Nis1examples}, the Lagrangian \eqref{eq:LstandardhypCarr} only contains the fields of this boost-invariant submultiplet and in particular the boost non-invariant fermion $\psi_-$ drops out of the action in the $\omega \rightarrow \infty$ limit. While the Lagrangian \eqref{eq:LstandardhypCarr} thus does not yield an equation of motion for $\psi_-$, such an equation can be retrieved by taking the limit of the equations of motion that result from the relativistic Lagrangian \eqref{eq:Lstandardhyp}. Doing this, one gets the following equations that are transformed into each other under the supersymmetry rules \eqref{eq:standardhypCarrsusy}:
\begin{subequations}\label{eq:standardhypeomslim}
    \begin{align}
    \label{eq:standardhypeomslim_1}
    \partial_t^{2} z^{i} + 4 \, m^2 \, z^{i} &= 0 \,, \\
    \label{eq:standardhypeomslim_2}
    \Gamma^{0} \, \partial_t \psi_{+} - 2 \, m \, \psi_{+} &= 0 \,,  \\
    \label{eq:standardhypeomslim_3}
    \Gamma^{0} \, \partial_t \psi_{-} + \Gamma^{a} \, \partial_{a} \psi_{+} - 2 \, m \, \psi_{-} &= 0 \,.
\end{align}
\end{subequations}
The equations of motion \eqref{eq:standardhypeomslim_1} and \eqref{eq:standardhypeomslim_2} are the ones that follow from the Lagrangian \eqref{eq:LstandardhypCarr}.

Computing the commutator of two supersymmetry transformations with parameters $\Xi_{i + 1}$ and $\Xi_{i + 2}$ on $z^{i}$, $\psi_{+}$ and $\psi_{-}$ gives:
\begin{align}
    \left[\delta_1, \delta_2\right] z^{i} &= \frac12 \, \bar{\Xi}^{j}_{+2} \Gamma^{0} \Xi_{j + 1} \, \partial_t z^{i} + m \, \bar{\Xi}^{j}_{+ 2} \Xi_{j + 1} \, z^{i} \,, \nonumber \\
    \left[\delta_1, \delta_2\right] \psi_{+} &= \frac12 \, \bar{\Xi}^{i}_{+2} \Gamma^{0} \Xi_{i + 1} \, \partial_t \psi_{+} + m \, \bar{\Xi}^{i}_{+ 2} \Xi_{i + 1} \, \psi_{+} + \frac14 \, \bar{\Xi}^{i}_{+2} \Xi_{i + 1} \left(\Gamma^{0} \partial_t \psi_{+} - 2 m \psi_{+}\right) \nonumber \\ & \qquad - \frac14 \bar{\Xi}^{i}_{+2} \Gamma^{0} \Xi_{i+1} \Gamma_{0} \left(\Gamma^{0} \partial_t \psi_{+} - 2 m \psi_{+}\right) \,, \nonumber \\
    \left[\delta_1, \delta_2\right] \psi_{-} &=
\frac12 \, \bar{\Xi}^{i}_{+2} \Gamma^{0} \Xi_{i + 1} \, \partial_t \psi_{-} + m \, \bar{\Xi}^{i}_{+ 2} \Xi_{i + 1} \, \psi_{-} \nonumber \\ & \qquad + \frac{\rmi}{2} \, \bar{\Xi}^{i}_{+2} \Gamma^{0} \Xi_{i+1} \, \left(\Gamma^{0} \, \partial_{t} \psi_{-} + \Gamma^{a} \, \partial_{a} \psi_{+} - 2 \, m \, \psi_{-} \right) \nonumber \\ & \qquad + \frac14 \left( \bar{\Xi}^{i}_{+1} \Gamma^{a} \Xi_{i-2} - \bar{\Xi}^{i}_{+2} \Gamma^{a} \Xi_{i-1}\right) \Gamma_{a} \left(\Gamma^{0} \, \partial_t \psi_{+} - 2 \, m \, \psi_{+} \right) \nonumber \\ & \qquad + \frac14 \left( \bar{\Xi}^{i}_{+1} \Gamma_{\star} \Xi_{i-2} - \bar{\Xi}^{i}_{+2} \Gamma_{\star} \Xi_{i-1}\right) \Gamma_{\star} \left(\Gamma^{0} \, \partial_t \psi_{+} - 2 \, m \, \psi_{+} \right) \,.
\end{align}
The first and second terms in each of these commutators correspond to a time translation, with parameter $\xi^0 = \tfrac12 \bar{\Xi}^i_{+2} \Gamma^0 \Xi_{i+1}$, and a U$(1)$ R-symmetry transformation, with parameter $\theta = -\rmi\, m\, \bar{\Xi}^i_{+2} \Xi_{i+1}$.\,\footnote{Since $\Xi_{i+}$ obeys the Symplectic Majorana condition \eqref{eq:symplcond}, one has that $\bar{\Xi}^{i}_{+2} \Xi_{i+1}$ is purely imaginary, so that it indeed corresponds to the parameter of a U$(1)$ transformation.} The other terms in the commutators on $\psi_+$ and $\psi_{-}$ correspond to equation of motion symmetries that vanish when using \eqref{eq:standardhypeomslim}. 

Let us finish this subsection by comparing the particle Carroll limit of the four-dimensional $\mathcal{N}=2$ hypermultiplet, using projection operators, with that of the $\mathcal{N}=1$ Wess-Zumino multiplet, using boost-invariant fermions. We have reviewed the latter limit in Appendix \ref{app:particleWZ}. Both limits lead to theories that realise an electric Carroll superalgebra, in which spatial translations do not appear in the commutator of two supercharges. However, the particle Carroll limit of the Wess-Zumino multiplet necessarily leads to a theory that involves a boost-invariant Carroll fermion, since the projections \eqref{kappa} are not compatible with the $D=4$ Majorana or Weyl conditions for $p=0$. The resulting `electric Carroll' Wess-Zumino multiplet is thus not of the reducible indecomposable kind that we encountered in this section. As a consequence, the limit of the Lagrangian of the $D=4$, $\mathcal{N}=1$ Wess-Zumino multiplet captures all equations that can be obtained by directly taking the limit of the equations of motion, unlike what happened above for the $D=4$, $\mathcal{N}=2$ hypermultiplet.

\subsection{The particle $D=4$, ${\mathcal{N}=2}$ Tachyonic Hypermultiplet}
\label{ssec:N=2_twisted}

Above we have discussed a particle Carroll limit of the standard $D=4$, $\mathcal{N}=2$ hypermultiplet that leads to an electric Carroll hypermultiplet. Its superalgebra only closes on the time translation and the limit of the action only contains time derivatives. In order to find a Carrollian hypermultiplet Lagrangian that is magnetic, i.e., also contains spatial derivatives, one needs to modify the relativistic theory, of which the limit is taken. It is well-known that magnetic Carroll scalars result from limits of tachyonic scalars \cite{deBoer:2021jej,Henneaux:2021yzg,Bergshoeff:2022eog}. It is thus natural to start from a deformation of the standard hypermultiplet into a tachyonic one to devise a limit that gives a magnetic Carroll hypermultiplet. In this subsection, we will consider such a tachyonic modification of the Lagrangian \eqref{eq:Lstandardhyp} and supersymmetry rules \eqref{eq:susystandardhyp}, that still maintains supersymmetry. We will use this as a starting point for a particle Carroll limit, that employs the projectors \eqref{kappa} to obtain a Carroll fermion that transforms non-trivially under boosts. To take this limit in a well-defined way, we will first apply a Hubbard-Stratonovich transformation and introduce auxiliary fields to rewrite the tachyonic hypermultiplet in a first order form. As we will see, this can be done so that the limit of both the action and supersymmetry transformations is well-defined and gives a Lagrangian that supersymmetrises the dynamics of a doublet of complex magnetic Carroll scalars. 

The field content of an $\mathcal{N}=2$ tachyonic hypermultiplet in $D=4$ is the same as that of the standard hypermultiplet, i.e., given by a doublet of complex scalars $Z^i$ (with $i=1,2$ and $Z_i$ denoting the complex conjugate of $Z^i$) and a Dirac fermion $\Psi$. However, in contrast to \eqref{eq:Lstandardhyp}, a free, tachyonic, massive hypermultiplet has the following Lagrangian:
\begin{align} \label{eq:Ltachhyper}
  \mathcal{L} = -\frac12 \partial_{\hat{A}} Z^i \partial^{\hat{A}} Z_i + \bar{\Psi} \Gamma_\star \Gamma^{\hat{A}} \partial_{\hat{A}} \Psi + 2 M \, \bar{\Psi} \Psi + 2 M^2 Z^i Z_i \,.
\end{align}
Here, $M$ is a mass parameter and the chirality matrix $\Gamma_\star$ is defined in \eqref{gamma5}. The presence of $\Gamma_\star$ in the kinetic term of the fermion field $\Psi$ is responsible for it being tachyonic \cite{Tanaka}. The Lagrangian \eqref{eq:Ltachhyper} is invariant under the following supersymmetry rules: 
\begin{alignat}{2} \label{eq:Qtachhyper}
  \delta Z^i &= - \bar{\xi}^i \Psi \,, \qquad \qquad \qquad & 
\delta \Psi &= -\frac12 \Gamma_\star \Gamma^{\hat{A}} \partial_{\hat{A}} Z^i \xi_i + M Z^i \xi_i \,. 
\end{alignat}
As in \eqref{eq:susystandardhyp}, we have denoted the doublet of supersymmetry parameters by $\xi_i$. They satisfy the Symplectic Majorana condition \eqref{eq:symplcond}, that is compatible with the particle Carroll projectors $P_{\pm}(0)$, as remarked under \eqref{eq:xipm}. The ensuing freedom to rescale $\xi_{i +}$ and $\xi_{i -}$ (defined in \eqref{eq:xipm}) independently without violating the Symplectic Majorana condition, is essential to take a ``magnetic limit" of \eqref{eq:Ltachhyper}.

To take this magnetic limit, we first apply a Hubbard-Stratonovich to rewrite \eqref{eq:Ltachhyper} in first order form
\begin{align} \label{eq:Ltachhyper1st}
  \mathcal{L} = G_{\hat{A}}{}^{i} \partial^{\hat{A}} Z_i + \partial_{\hat{A}} Z^i G^{\hat{A}}{}_{i} + 2 G_{\hat{A}}{}^i G^{\hat{A}}{}_i + \bar{\Psi} \Gamma_\star \Gamma^{\hat{A}} \partial_{\hat{A}} \Psi + 2 M\, \bar{\Psi} \Psi + 2 M^2 Z^i Z_i \,.
\end{align}
Here, $G_{\hat{A}}{}^i$ (with complex conjugates $G_{\hat{A}\, i}$) are a doublet of complex (non-gauge) vectors. Integrating them out, using their own equations of motion, reproduces the second order tachyonic hypermultiplet Lagrangian \eqref{eq:Ltachhyper}. The Lagrangian \eqref{eq:Ltachhyper1st} is invariant under 
\begin{align} \label{eq:Qtachhyper1st}
    \delta Z^i &= - \bar{\xi}^i \Psi \,, \nonumber \\
    \delta \Psi &= G_{\hat{A}}{}^i \Gamma_\star \Gamma^{\hat{A}} \xi_i + M Z^i \xi_i + a \left(2 G_{\hat{A}}{}^i + \partial_{\hat{A}} Z^i \right) \Gamma_\star \Gamma^{\hat{A}} \xi_i \,, \nonumber \\
  \delta G_{\hat{A}}{}^{i} &= - \frac12 \, \bar{\xi}^{i} \Gamma_{\hat{A}\hat{B}} \partial^{\hat{B}} \Psi - M \bar{\xi}^{i} \Gamma_{\hat{A}} \Gamma_{\star} \Psi - a\, \bar{\xi}^{i} \Gamma_{\hat{A}} \left( \Gamma^{\hat{B}} \partial_{\hat{B}} \Psi + 2 M \Gamma_{\star} \Psi\right) \,.
\end{align}
The passage from \eqref{eq:Qtachhyper} to \eqref{eq:Qtachhyper1st} is not unique, but only determined up to terms that vanish on-shell. These terms that correspond to a freedom to redefine the supersymmetry rules with equation of motion symmetries, are the ones that are multiplied with the parameter $a$ in \eqref{eq:Qtachhyper1st}. We have written them explicitly, since they can potentially contribute to the cancellation of divergences in the particle Carroll limit of the supersymmetry transformations.

To take the particle Carroll limit, we split the index $\hat{A}$ as $\hat{A} = \{0, a\}$, with $a = 1, 2, 3$, decompose $\Psi$ into $\Psi_{\pm} = P_{\pm}(0) \Psi$ and redefine the fields, mass parameter and coordinates with a parameter $\omega$ as follows:
\begin{align} \label{eq:rescfields}
    X^0 &= \frac{t}{\omega} \,, \qquad X^a = x^a \,, \qquad Z_i = z_i \,, \quad \Psi_+ = \psi_+ \,, \qquad \Psi_- = \frac{1}{\omega} \, \psi_- \,, \nonumber \\  G_0{}^i &= \frac{1}{\omega} \, g_0{}^i \,, \qquad G_a{}^i = g_{a}{}^i \,, \qquad M = m \,.
\end{align}
Performing these steps in the Lagrangian \eqref{eq:Ltachhyper1st} and taking the $\omega \rightarrow \infty$ limit then leads to:
\begin{align} 
    \label{eq:Ltach1stmagnlimit}
    \mathcal{L} &= - g_{0}{}^i \partial_{t} z_i - g_{0 i} \partial_t z^i + g_{a}{}^i \partial^a z_i + \partial_a z^i g^{a}{}_i + 2 g_{a}{}^i g^{a}{}_i + \bar{\psi}_{+} \Gamma_\star \Gamma^0 \partial_t \psi_- + \bar{\psi}_{-} \Gamma_\star \Gamma^0 \partial_t \psi_+  \nonumber \\ & \qquad + \bar{\psi}_{+} \Gamma_\star \Gamma^a \partial_a \psi_+ + 2 m \bar{\psi}_{+} \psi_+  + 2 m^2  z^i z_i \,.
\end{align}
Next, we apply the redefinitions \eqref{eq:rescfields}, along with the following rescaling of the supersymmetry parameters
\begin{align}
    \xi_{i+} = \Xi_{i+} \,, \qquad \qquad \qquad \xi_{i-} = \frac{1}{\omega} \, \Xi_{i-} \,,
\end{align}
in the supersymmetry rules \eqref{eq:Qtachhyper1st}. It is then found that the $\omega \rightarrow \infty$ limit is well-defined for $a = 0$ and the resulting supersymmetry rules, that leave \eqref{eq:Ltach1stmagnlimit} invariant, are given by: 
\begin{align}
    \label{eq:magnhypsusys}
    \delta z^i &= - \bar{\Xi}^{i}_{+} \psi_{+} \,, \nonumber \\
    \delta \psi_+ &= g_a{}^i \Gamma_\star \Gamma^a \Xi_{i+} + m z^i \Xi_{i+} \,, \nonumber \\
    \delta \psi_- &= g_0{}^i \Gamma_\star \Gamma^0 \Xi_{i+} + g_a{}^i \Gamma_\star \Gamma^a \Xi_{i-} + m z^i \Xi_{i-} \,, \nonumber \\
    \delta g_{0}{}^{i} &= -\frac12 \, \bar{\Xi}^{i}_{+} \Gamma_{0a} \partial^a \psi_{-} -\frac12 \, \bar{\Xi}^{i}_{-} \Gamma_{0a} \partial^a \psi_{+} - m \bar{\Xi}^{i}_{+} \Gamma_{0} \Gamma_{\star} \psi_{-} - m \bar{\Xi}^{i}_{-} \Gamma_{0} \Gamma_{\star} \psi_{+} \,, \nonumber \\
    \delta g_{a}{}^{i} &= -\frac12 \bar{\Xi}^{i}_{+} \Gamma_{a} \Gamma^{0} \partial_t \psi_{-} - \frac12 \bar{\Xi}^{i}_{-} \Gamma_{a} \Gamma^{0} \partial_t \psi_{+} - \frac12 \bar{\Xi}^{i}_{+} \Gamma_{ab} \partial^{b} \psi_{+} - m \bar{\Xi}^{i}_{+} \Gamma_{a} \Gamma_{\star} \psi_{+} \,.
\end{align}
Focusing on the bosonic part of \eqref{eq:Ltach1stmagnlimit}, we note that $g_{a}{}^i$ and $g^{a}{}_i$ can be integrated out, using each other's equations of motion. Doing this, one finds that the bosonic part of \eqref{eq:Ltach1stmagnlimit} gives the Lagrangian of a doublet of magnetic Carroll scalars \cite{deBoer:2021jej, Henneaux:2021yzg,Bergshoeff:2022eog}. The Lagrangian \eqref{eq:Ltach1stmagnlimit} supersymmetrises this doublet and can thus be viewed as that of a magnetic Carroll version of a free hypermultiplet.

Let us finish this section with a comment about the superalgebra that is closed by the transformations \eqref{eq:magnhypsusys}. Since the latter leave the action \eqref{eq:Ltach1stmagnlimit} invariant, one might be tempted to surmise that this superalgebra is a magnetic Carroll one, in which the anti-commutators of the supercharges contain both time and spatial translations. However, upon explicitly calculating the commutator of the supersymmetry rules \eqref{eq:magnhypsusys}, one finds that the result does not neatly close onto translation generators on all fields. This can already be observed at the level of the relativistic supersymmetry rules \eqref{eq:Qtachhyper} or \eqref{eq:Qtachhyper1st}, so it is not an artefact of the particle Carroll limit. The transformations \eqref{eq:Qtachhyper}, \eqref{eq:Qtachhyper1st} and \eqref{eq:magnhypsusys} necessarily close onto symmetries of the actions \eqref{eq:Ltachhyper}, \eqref{eq:Ltachhyper1st} and \eqref{eq:Ltach1stmagnlimit}, that are left invariant by them.  As free actions, \eqref{eq:Ltachhyper}, \eqref{eq:Ltachhyper1st} and \eqref{eq:Ltach1stmagnlimit} however exhibit unusual symmetries that do not survive the introduction of interactions. We can thus conclude that such unusual symmetries are needed for the superalgebra closure, making it difficult to construct an interacting version of the above found magnetic Carroll hypermultiplet in a straightforward manner.\footnote{This seems to be different from integrable systems, where interactions can be added without spoiling the algebra of the higher conserved charges. The issue here is that there is no conventional superalgebra to start with.}

%%%%%%%%%%%%%%%%%%%%%%%%%%%%%%%%%%%%%%%%%%%%%%%%%%%%%%%%%%%%%%%%%%%%%%%%%%%%%%%%%%%%%%%%%%%%%%%%%%%%%%%%%%%%%%%%%%%%%%%%%%%%%%%%%%%%%%%%%%%%%%%%%%%%%%%%%%%%%%%%%%%%%%%%%%%%%%%%%%%%%%%%%%%%%%%%%%%%%%%%%%%%%%%%%%%%%%%%%%%%%%%%%%%%%%%%%%%%%%%%%%%%%%%%%%%%%%%%%%%%%%%%%%%%%%%%%%%%%%%%%%%%%%%%%%%%%%%%%%%%%%%%%%%%%%%%%%%%%%%%%%%%%%%%

\section{Outlook}

Our discussion of Carroll projection operators can naturally be extended   to the Galilei case. 
Interestingly, the projection operators that we defined in eq.~\eqref{kappa} also occur, using the static gauge,  in the definition of the so-called kappa-symmetry rules that are symmetries of relativistic super $p$-brane actions.\,\footnote{The kappa-symmetry of super $p$-branes also requires a certain gamma-matrix identity to be valid.} This is consistent with the fact that the class of $p$-brane Carroll fermions, given in Table 3, includes the super $p$-branes of the so-called brane-scan. For instance, for $D=11$, Table 3 contains the M2- and M5-brane.

All our examples of Carroll limits of matter multiplets, that exhibit conventional supersymmetry, resulted into electric or longitudinal superalgebras, in which two supersymmetries commute onto a translation in the time or longitudinal directions.
Recently, an example of a Carroll supermultiplet with a magnetic superalgebra has been constructed \cite{Bulunur:2026yav}.  In this work, we have obtained a second example of a supersymmetrisation of magnetic Carroll scalars as a particle Carroll limit of a $D=4$, $\mathcal{N}=2$ tachyonic hypermultiplet. Both examples have in common that they make use of an unconventional supersymmetry that reminds of the so-called star supergravities introduced by Hull \cite{Hull:1998vg,Hull:1998ym,Hull:1998fh}. It would be interesting to construct more examples  of Carroll limits that yield a magnetic or transverse superalgebra.
Furthermore, in section \ref{sec:algebra} we encountered a third possible Carroll contraction of the $\mathcal{N}=1$ Poincar\'e superalgebra that leads to the longitudinal superalgebra given in \eqref{middle_case}. It would be interesting to construct a field theory realisation of this superalgebra.

In this work we did not consider BPS decoupling limits. Such   limits require  a fine-tuning of coefficients and often lead to a central extension of the symmetry algebra. In the case of Carroll symmetries such  limits have been discussed in \cite{Gomis:2023eav,Blair:2025nno,Bergshoeff:2026bkk}.  A natural extension of our work is to construct the Carroll decoupling limit of a supergravity theory in the same way as this has been done in the Galilei case for $D=10$\,, $\mathcal{N}=1$ supergravity \cite{Bergshoeff:2021bmc}. Such a BPS decoupling $p$-brane Carroll limit can only be defined if the corresponding $(p+1)$-form field has a `wrong sign' kinetic term leading to so-called Euclidean branes, where the time is in one of the transverse directions.
Following \cite{Hull:1998vg,Hull:1998ym,Hull:1998fh},
one can take, for instance, a Carroll particle BPS decoupling limit of IIA${}^\star$ supergravity and a Carroll string BPS decoupling limit of IIB${}^\prime$ supergravity. Since Euclidean branes have a Euclidean worldvolume, these limits might require the introduction of new Carroll projection operators that are based upon these Euclidean worldvolumes.

When discussing string Carroll matter, we found several examples where  not all fields occurred in the limit of the action and those fields who did  form a submultiplet. This is reminiscent to what happens when we take the string  Carroll limit of the first-order Einstein-Hilbert action. In that case only the curvature of longitudinal rotations survives in the action, while the spin-connection fields corresponding to Carroll boosts and transverse rotations are missing. It would be interesting to also consider for this case the string Carroll limit of the equations of motion and to see whether they  would bring in the missing spin-connection fields. 

In this article, we have discussed the cases of minimal and minimally extended supersymmetry, namely $\mathcal{N}=1$ and $\mathcal{N}=2$. A final important direction for future research is to understand how our results can be extended to theories with maximal supersymmetry. This question is particularly relevant for holography, since the bosonic sector of the magnetic Carroll $\mathcal{N}=4$ super Yang-Mills (SYM) arises when taking the Carroll limit of the AdS$_5$/CFT$_4$ correspondence \cite{Fontanella:2025tbs}, see also \cite{Fontanella:2026gaq, Fontanella:2026fzs} for reviews. It would be interesting to study whether the fermionic sector of the magnetic Carroll $\mathcal{N}=4$ SYM can be obtained directly from a Carroll limit of ordinary $\mathcal{N}=4$ SYM, or whether a twisted version of the latter is required, in a way that is compatible with the irreducibility conditions.

\section*{Acknowledgments}
%%%%%%%%%%%%%%%%%%%%%%%%%%%%%%%%%%%%%%

We thank Sucheta Majumdar, Niels Obers, Luca Romano, Elena Sim\'on F\'elix and Sara Zeko for discussions. AF was partially supported by the Research Ireland Pathway Programme ``Integrability in Non-Lorentzian Holography'' (grant number 24/PATH-S/12557) and partially by the SFI-Royal Society (grant number RFF$\backslash$EREF$\backslash$210373). 
AF thanks Lia for her permanent support. The work of JR and EB is supported by the Croatian Science Foundation project IP-2022-10-5980 ``Non-relativistic supergravity and applications'' and by the European Union-NextGenerationEU. The views and opinions expressed are those of the authors only and do not necessarily reflect the official views of the European Union or the European Commission. Neither the European Union nor the European Commission can be held responsible for them.

\vspace{-5mm}
\paragraph{AI statement.} This paper was written without the use of AI.

\setcounter{section}{0}

\appendix
\section{Conventions}
\label{App:Conventions}

For flat Minkowski indices, we use  hatted Latin capital indices $\hat A$, $\hat B$, $\cdots (= 0, 1, \cdots, D-1)$. In a foliated geometry, these indices will often be split into $p+1$ longitudinal ones, denoted by upper case Latin indices $A$, $B$, $\cdots (= 0,1,\cdots,p)$ and $D-p-1$ transverse ones, denoted by lower case Latin indices $a$, $b$, $\cdots (= p+1, p+2, \cdots, D-1)$. In case $p=0$, we simply write 0, instead of the longitudinal index $A$ that only takes on a single value. 

The Minkowski metric $\eta_{\hat A\hat B}$ used in this paper has mostly plus signature: $\eta_{\hat A\hat B} = \mathrm{diag}(-1,+1,+1, \cdots, +1)$ and the gamma-matrices obey the following Clifford algebra relation:
\begin{align}
    \{\Gamma_{\hat A}, \Gamma_{\hat B}\} = 2 \eta_{\hat A\hat B} \mathds{1} \,.
\end{align}
Writing $A=(0,i)$ with $i=1,\cdots,D-1$, these gamma-matrices  satisfy the following Hermiticity properties: 
\begin{align}
    \left( \Gamma^0 \right)^{\dagger} = - \Gamma^0 \, , \qquad \qquad \qquad 
    \left( \Gamma^i \right)^{\dagger} = \Gamma^i \,.
\end{align}

There always exists a charge conjugation matrix $C$ and two numbers $\epsilon = \pm 1, \eta = \pm 1$ such that the symmetry properties of $C$ and $C\Gamma^{\hat A}$ are given by
\begin{equation}
    \label{eq:epsetaCmat}
C^{\rm T} = -\epsilon C\,, \hskip 2truecm \big(C\Gamma^{\hat A}\big)^{\rm T} =   \epsilon\eta \,C\Gamma^{\hat A}\,.
\end{equation}
Counting the number of symmetric and antisymmetric matrices, using these two rules, leads to restrictions on the values of $\epsilon$ and $\eta$, as given in Table 1 of \cite{VanProeyen:1999ni}. It turns out that in odd dimensions there is a unique choice, whereas in even  dimensions there are two choices corresponding to two inequivalent representations of the gamma-matrices, see, e.g. \cite{VanProeyen:1999ni}. 

The $D$-dimensional analogue of the four-dimensional chirality matrix $\Gamma_5$ is defined by
\begin{equation}\label{gamma5}
\Gamma_\star \equiv (-i)^{D/2+1}\, \Gamma_0\Gamma_1\cdots \Gamma_{D-1}\,, \hskip 1.5truecm \Gamma_\star\Gamma_\star = 1\,.
\end{equation}

When discussing reality conditions on spinors, it is convenient to introduce the following related matrix
\begin{equation}\label{B}
    B^{\rm T} = -C\Gamma_0\hskip .5truecm
    {\rm such \ that}\hskip .5truecm B^\star B = \epsilon\eta\mathds{1}\,.
\end{equation}

The Dirac conjugate of a spinor is defined as
\begin{eqnarray}
    \bar{\Psi} \equiv \rmi \Psi^{\dagger} \Gamma^0 \,.
\end{eqnarray}
The complex conjugate of a product of (Grassmann-valued) spinor components $\varepsilon_\alpha$, $\psi_\beta$ is defined as the product of their complex conjugates in reverse order:
\begin{eqnarray}
    (\varepsilon_{\alpha} \psi_{\beta})^{*} =  \psi_{\beta}^{*} \varepsilon_{\alpha}^{*} \, . 
\end{eqnarray}

We note the following useful commutation properties of the projectors $P_{\pm}(p)$ defined in eq.~(\ref{kappa}): 
\begin{eqnarray}
    &&P_{\pm}(p) \Gamma^A = \Gamma^A P_{\pm}(p) \hskip .5truecm p {\rm \ even}\, , \hskip .5truecm
 P_{\pm}(p) \Gamma^A = \Gamma^A P_{\mp}(p) \hskip .5truecm p {\rm \ odd}\, ,   
    \\[.1truecm]
    &&P_{\pm}(p) \Gamma^a = \Gamma^a P_{\mp}(p) \,\,\hskip .5truecm p {\rm \ even}\, ,\,\, \hskip .5truecm
P_{\pm}(p) \Gamma^a = \Gamma^a P_{\pm}(p) \hskip .5truecm p {\rm \ odd}\, ,     
    \\[.1truecm]
    &&P_{\pm}(p) \Gamma_{\star} = \Gamma_{\star} P_{\mp}(p)\,\, \hskip .5truecm p {\rm \ even}\,\,\,,\hskip .5truecm
 P_{\pm}(p) \Gamma_{\star} = \Gamma_{\star} P_{\pm}(p) \hskip .5truecm p {\rm \ odd}\,.   
    \qquad
\end{eqnarray}
Furthermore, projected spinors obey the following properties: 
\begin{eqnarray}
    \bar{\Psi}_{\pm} = \bar{\Psi}_{\pm} P_{\pm}(p) \,, \hskip .5truecm p {\rm \ even}\, , \hskip .5truecm
 \bar{\Psi}_{\pm} = \bar{\Psi}_{\pm} P_{\mp}(p) \,, \hskip .5truecm p {\rm \ odd}
    %\,, \qquad \qquad \qquad \Gamma^0 \Psi_{\pm} = \mp \rmi \Psi_{\pm} \,.
\end{eqnarray}
Given two 10-dimensional right-handed Majorana-Weyl spinors $\epsilon_1$ and $\epsilon_2$, the following Fierz rearrangement formula holds:
\begin{align}
    \label{eq:10DFierz}
    \epsilon_2 \bar{\epsilon}_1 - \epsilon_1 \bar{\epsilon}_2 = \frac18 \bar{\epsilon}_2 \Gamma^{\hat{A}} \epsilon_1 \Gamma_{\hat{A}} P_L + \frac{1}{1920} \bar{\epsilon}_2 \Gamma^{\hat{A}_1 \cdots \hat{A}_5} \epsilon_1 \Gamma_{\hat{A}_1 \cdots \hat{A}_5} P_L \,. 
\end{align}

\section{Transformations of Scalar, Spinor and Vector Fields} \label{app:trafoapp}

We consider a $D$-dimensional Minkowski spacetime,  equipped with inertial frame coordinates $X^{\hat{A}}$, with $\hat{A}\in \{ 0, ..., D-1\}$.  
 The infinitesimal Lorentz transformations with parameters $\Lambda^{\hat{A}\hat{B}} = - \Lambda^{\hat{B}\hat{A}}$ act on the spacetime coordinates as 
\begin{eqnarray}\label{string_Lorentz_coords}
    \delta X^{\hat{A}} \equiv X'^{\hat{A}} - X^{\hat{A}} = - \Xi^{\hat{A}} \, , \qquad\qquad
    \Xi^{\hat{A}} = \Lambda^{\hat{A}}{}_{\hat{B}} X^{\hat{B}} \, . 
\end{eqnarray}
The field content of the multiplets, considered in this paper, comprises scalar $\Phi$, spinor $\Psi$ and vector $A_{\hat{A}}$ fields.  These fields transform under infinitesimal Lorentz transformations as 
\begin{subequations}
    \begin{align}\label{Lorentz_transf_fields}
\delta \Phi &= \Xi^{\hat{A}} \partial_{\hat{A}} \Phi \, , \\
\delta \Psi &= \Xi^{\hat{A}} \partial_{\hat{A}} \Psi - \frac{1}{4} \Lambda^{\hat{A} \hat{B}} \Gamma_{\hat{A} \hat{B}} \Psi \, , \\
\delta A^{\hat{A}} &= \Xi^{\hat{B}} \partial_{\hat{B}} A^{\hat{A}} - \Lambda^{\hat{A}}{}_{\hat{B}} A^{\hat{B}} \, .
    \end{align}
\end{subequations}
The $p$-brane Carroll limit is implemented by splitting the spacetime index $\hat{A} = (A,a)$, with $A \in \{0, \cdots, p\}$ and $a \in \{p+1, \cdots, D-1\}$ and by rescaling the coordinates as  
\begin{eqnarray}
    X^A = \frac{x^A}{\omega} \, , \qquad\qquad 
    X^a = x^a \, . 
\end{eqnarray}
Additionally, to perform the $p$-brane Carroll contraction of the Lorentz algebra, the Lorentz parameters are required to rescale as well as 
\begin{eqnarray}
    \Lambda^{AB} = \lambda^{AB} \, , \qquad
    \Lambda^{Aa} = \frac{\lambda^{Aa}}{\omega} \, , \qquad
    \Lambda^{ab} = \lambda^{ab} \, .
\end{eqnarray}

\emph{Scalar field.} The infinitesimal Lorentz transformations \eqref{Lorentz_transf_fields} are invariant under a global rescaling of the fields. This means that if we rescale 
\begin{eqnarray}
    \Phi = \omega^{\alpha} \phi \, , 
\end{eqnarray}
with $\alpha$ an arbitrary real number, in the $p$-brane Carroll limit $\omega \to \infty$ the field $\phi$ transforms as 
\begin{eqnarray}
    \phi = \xi^A \frac{\partial \phi}{\partial x^A} + \xi^a \frac{\partial \phi}{\partial x^a} \, , 
\end{eqnarray}
where $(\xi^A, \xi^a)$ are derived from \eqref{string_Lorentz_coords}, and read 
\begin{eqnarray}
    \xi^A = - \delta x^A = \lambda^A{}_B x^B + \lambda^A{}_b x^b \, , \qquad\qquad
    \xi^a = -\delta x^a = \lambda^a{}_b x^b \, . 
\end{eqnarray}

\emph{Spinor field.} 
Spinors will be decomposed using the  Carroll projectors  $P_{\pm} (p)$ as follows:
\begin{equation} %\label{kappa}
\Psi_{\pm} = P_{\pm}(p) \Psi \,.
\end{equation}
The two projected components are then rescaled as 
\begin{eqnarray}
    \Psi_{\pm} = \omega^{\pm 1/2 + \delta} \psi_{\pm} \, , 
\end{eqnarray}
where $\delta$ is an arbitrary real number. With these substitutions, and in the $\omega\to \infty$ limit, the two projected components of the spinor field transform as 
\begin{subequations}
    \begin{align}
\delta \psi_+ &= \xi^A \frac{\partial \psi_+}{\partial x^A} + \xi^a \frac{\partial \psi_+}{\partial x^a} - \frac{1}{4} \left( \lambda^{AB} \Gamma_{AB} + \lambda^{ab} \Gamma_{ab} \right) \psi_+ \, , \\
\delta \psi_- &= \xi^A \frac{\partial \psi_-}{\partial x^A} + \xi^a \frac{\partial \psi_-}{\partial x^a}  
- \frac{1}{4} \left( \lambda^{AB} \Gamma_{AB} + \lambda^{ab} \Gamma_{ab} \right) \psi_- 
- \frac{1}{2} \lambda^{Aa} \Gamma_{Aa} \psi_+ \, , 
    \end{align}
\end{subequations}
We stress that both $\psi_+$ and $\psi_-$ transform under the longitudinal Lorentz algebra $\mathfrak{so}(1,p)$ and the transverse rotations $\mathfrak{so}(D-p-1)$. However only $\psi_-$ transforms under Carroll boosts into $\psi_+$.

\emph{Vector field.} The longitudinal and transverse components of the vector field are rescaled as 
\begin{equation}
    A_A = \omega^{1+\gamma} a_A \, , \qquad\qquad
    A_a = \omega^{\gamma} a_a \, ,
\end{equation}
where $\gamma$ is an arbitrary real number. With these substitutions, and in the $\omega\to \infty$ limit, the longitudinal and transverse components of the vector field transform as  
\begin{subequations}
    \begin{align}
\delta a_A &= \xi^B \frac{\partial a_A}{\partial x^B} + \xi^b \frac{\partial a_A}{\partial x^b} - \lambda_A{}^B \, a_B \, , \\
\delta a_a &= \xi^B \frac{\partial a_a}{\partial x^B} + \xi^b \frac{\partial a_a}{\partial x^b} - \lambda_a{}^b \, a_b - \lambda_a{}^A \, a_A\, . 
    \end{align}
\end{subequations}
Here, $a_A$ (resp. $a_a$) transforms under $\mathfrak{so}(1,p)$ (resp. $\mathfrak{so}(D-p-1)$). In addition, only $a_a$ transforms into $a_A$ under Carroll boosts.

\section{Computation of commutators of supersymmetry}
\label{App:commutators_susy}

In this appendix we give a few technical details of the computation of the supersymmetry commutators of the 4$D$ string Wess-Zumino multiplet and the string 10$D$ vector multiplet that were discussed in section 4.

\subsection{The string $D=4$ Wess-Zumino multiplet}

In this subsection we derive the two commutators \eqref{susy_WZ_fermi}. For this computation, the following Fierz relations are useful:
\begin{align}
    \label{eq:4Dfierz}
    P_R \varepsilon_{-2} \bar{\varepsilon}_{-1} P_L &= - \frac12 \bar{\varepsilon}_{-1} \Gamma_{A} P_R \varepsilon_{-2} \Gamma^{A} P_L P_+(1) \,, \nonumber \\
    P_L \varepsilon_{-2} \bar{\varepsilon}_{-1} P_R &= - \frac12 \bar{\varepsilon}_{-1} \Gamma_{A} P_L \varepsilon_{-2} \Gamma^{A} P_R P_+(1) \,, \nonumber \\
    P_R \varepsilon_{+2} \bar{\varepsilon}_{-1} P_L &= - \frac12 \bar{\varepsilon}_{-1} \Gamma_{a} P_R \varepsilon_{+2} \Gamma^{a} P_L P_+(1) \,, \nonumber \\
    P_L \varepsilon_{-2} \bar{\varepsilon}_{+1} P_R &= - \frac12 \bar{\varepsilon}_{+1} \Gamma_{a} P_L \varepsilon_{-2} \Gamma^{a} P_R P_-(1) \,.
\end{align}
Using the first of these, the commutator of two supersymmetries on $\psi_{L+}$ is found to be given by
\begin{align}
    \left[\delta(\varepsilon_1),\delta(\varepsilon_2)\right] \psi_{L+} 
    &= \frac14 \bar{\varepsilon}_{-2} \Gamma_{B} \varepsilon_{-1} \Gamma^{AB} \partial_{A} \psi_{L+} + \frac14 \bar{\varepsilon}_{-2} \Gamma^{A} \varepsilon_{-1} \partial_{A} \psi_{L+} \,.
\end{align}
The first term on the right-hand side is equal to the second one, as the following argument shows:
\begin{align}
    \label{eq:wvduality}
     \bar{\varepsilon}_{-2} \Gamma_B \varepsilon_{-1} \Gamma^{AB} \partial_{A} \psi_{L+}  &= - \varepsilon^{AB} \bar{\varepsilon}_{-2} \Gamma_B \varepsilon_{-1} \Gamma^{01} \partial_A \psi_{L+} = \varepsilon^{AB} \bar{\varepsilon}_{-2} \Gamma_{B} \Gamma^{01} \varepsilon_{-1} \partial_A \psi_{L+} \nonumber \\ &= \bar{\varepsilon}_{-2} \Gamma_{B} \Gamma^{BA} \varepsilon_{-1} \partial_{A} \psi_{L+} = \bar{\varepsilon}_{-2} \Gamma^A \varepsilon_{-1} \partial_A \psi_{L+} \,.
\end{align}
Here, we have used the epsilon symbol $\varepsilon^{AB}$ that is normalised as $\varepsilon_{01} = 1$ and $\varepsilon^{01}=-1$. One thus finds that
\begin{align}
    \left[\delta(\varepsilon_1),\delta(\varepsilon_2)\right] \psi_{L+} &= \frac12 \bar{\varepsilon}_{-2} \Gamma^{A} \varepsilon_{-1} \partial_{A} \psi_{L+} \,,
\end{align}
i.e., the superalgebra closes off-shell onto a longitudinal translation on $\psi_{L+}$. A similar conclusion holds for the commutator on $\psi_{L-}$, that is given by:
\begin{align}
    \left[\delta(\varepsilon_1),\delta(\varepsilon_2)\right] \psi_{L-} =& \ \frac12 \Gamma^{A} P_R \varepsilon_{+2} \bar{\varepsilon}_{-1} P_L \partial_{A} \psi_{L+} + \frac12 \Gamma^{a} P_R \varepsilon_{-2} \bar{\varepsilon}_{-1} P_L \partial_{a} \psi_{L+} \nonumber \\ &+ \frac12 P_L \varepsilon_{-2} \bar{\varepsilon}_{+1} P_R \Gamma^{A} \partial_{A} \psi_{L+} + \frac12 P_L \varepsilon_{-2} \bar{\varepsilon}_{-1} P_R \Gamma^{A} \partial_{A} \psi_{L-} \nonumber \\ &+ \frac12 P_L \varepsilon_{-2} \bar{\varepsilon}_{-1} P_R \Gamma^{a} \partial_{a} \psi_{L+} - (1 \leftrightarrow 2) \,.
\end{align}
Upon using the Fierz relations \eqref{eq:4Dfierz}, one finds that all terms that involve $\psi_+$ vanish. After Fierzing, the remaining terms that involve $\psi_-$ are given by:
\begin{align}
    \left[\delta(\varepsilon_1),\delta(\varepsilon_2)\right] \psi_{L-} 
    &= \frac14 \bar{\varepsilon}_{-2} \Gamma_{B} \varepsilon_{-1} \Gamma^{BA} \partial_{A} \psi_{L-} + \frac14 \bar{\varepsilon}_{-2} \Gamma^{A} \varepsilon_{-1} \partial_{A} \psi_{L-} \,.
\end{align}
Similar to \eqref{eq:wvduality}, one has that 
\begin{align}
    \bar{\varepsilon}_{-2} \Gamma_{B} \varepsilon_{-1} \Gamma^{BA} \partial_{A} \psi_{L-} = \bar{\varepsilon}_{-2} \Gamma^{A} \varepsilon_{-1} \partial_{A} \psi_{L-} \,,
\end{align}
so that one indeed finds off-shell closure of the superalgebra onto a longitudinal translation on $\psi_{L-}$:
\begin{align}
    \left[\delta(\varepsilon_1),\delta(\varepsilon_2)\right] \psi_{L-} &= \frac12 \bar{\varepsilon}_{-2} \Gamma^{A} \varepsilon_{-1} \partial_{A} \psi_{L-} \,.
\end{align}

\subsection{The string $D=10$ vector multiplet} 

In this subsection, we detail the calculation of the commutators \eqref{eq:vectmultcomm1} and \eqref{eq:vectmultcomm2}. For the commutator \eqref{eq:vectmultcomm1} on $\psi_+$ one proceeds as follows. Using the Fierz relation
\begin{align}
    \label{eq:Fierzpp}
\varepsilon_{+2}\bar{\varepsilon}_{+1} - \varepsilon_{+1} \bar{\varepsilon}_{+2} = \frac18 \bar{\varepsilon}_{+2} \Gamma_A \varepsilon_{+1} \Gamma^A P_L P_-(1) + \frac{1}{384} \bar{\varepsilon}_{+2} \Gamma_{Aabcd} \varepsilon_{+1} \Gamma^{Aabcd} P_L P_-(1)\,,
\end{align}
that is obtained by suitably projecting \eqref{eq:10DFierz}, one obtains
\begin{align}
    \label{eq:commpsiplus1}
    \left[\delta_1, \delta_2\right] \psi_+ &= - \frac{1}{16} \bar{\varepsilon}_{+2} \Gamma_C \varepsilon_{+1} \Gamma^{AB} \Gamma^{C} \Gamma_{B} \partial_{A} \psi_+ - \frac{1}{768} \bar{\varepsilon}_{+2} \Gamma_{Cabcd} \varepsilon_{+1} \Gamma^{abcd} \Gamma^{AB} \Gamma^{C} \Gamma_{B} \partial_{A} \psi_+ \nonumber \\
    &= \frac{1}{16} \bar{\varepsilon}_{+2} \Gamma^{B} \varepsilon_{+1} \Gamma_{B} \, \Gamma^A \partial_A \psi_+ + \frac{1}{768} \bar{\varepsilon}_{+2} \Gamma^{Babcd} \varepsilon_{+1} \Gamma_{Babcd} \, \Gamma^A \partial_A \psi_+ \,,
\end{align}
where in the second step we have used the gamma-matrix identity
\begin{align}
    \Gamma^{AB} \Gamma^{C} \Gamma_{B} = - \Gamma^{C} \Gamma^{A} \,.
\end{align}
The result for the commutator \eqref{eq:commpsiplus1} is at first sight puzzling, since it is on-shell zero and lacks the expected longitudinal translation term. This puzzle is however resolved by noting that this translation term is also on-shell zero. Indeed, one has
\begin{align}
    \bar{\varepsilon}_{+2} \Gamma^{A} \varepsilon_{+1} \partial_{A} \psi_+ &= \bar{\varepsilon}_{+2} \Gamma^{A} \Gamma^{01} \varepsilon_{+1} \partial_{A} \psi_+ = \frac12 \varepsilon_{BC} \bar{\varepsilon}_{+2} \Gamma^{A} \Gamma^{BC} \varepsilon_{+1} \partial_{A} \psi_+ \nonumber \\ &= - \bar{\varepsilon}_{+2} \Gamma^{B} \varepsilon_{+1} \varepsilon_{BA} \partial^{A} \psi_+ = \bar{\varepsilon}_{+2} \Gamma^{B} \varepsilon_{+1} \Gamma_{BA} \partial^{A} \psi_+  \nonumber \\
    &= \bar{\varepsilon}_{+2} \Gamma^{B} \varepsilon_{+1} \Gamma_{B} \, \Gamma^A \partial_A \psi_+ - \bar{\varepsilon}_{+2} \Gamma^A \varepsilon_{+1} \partial_A \psi_+ \,,
\end{align}
from which one infers that
\begin{align}
    \label{eq:transliseom}
    \bar{\varepsilon}_{+2} \Gamma^{A} \varepsilon_{+1} \partial_A \psi_+ = \frac12 \bar{\varepsilon}_{+2} \Gamma^{B} \varepsilon_{+1} \Gamma_{B} \, \Gamma^A \partial_A \psi_+ \,.
\end{align}
Adding and subtracting the longitudinal translation of $\psi_+$ in \eqref{eq:commpsiplus1} and using \eqref{eq:transliseom}, one finds that \eqref{eq:commpsiplus1} can be rewritten as
\begin{align}
    \left[\delta_1, \delta_2\right] \psi_+ &= \bar{\varepsilon}_{+2} \Gamma^{A} \varepsilon_{+1} \partial_A \psi_+ - \frac{7}{16} \bar{\varepsilon}_{+2} \Gamma^{B} \varepsilon_{+1} \Gamma_{B} \, \Gamma^A \partial_A \psi_+ + \frac{1}{768} \bar{\varepsilon}_{+2} \Gamma^{Babcd} \varepsilon_{+1} \Gamma_{Babcd} \, \Gamma^A \partial_A \psi_+ \,.
\end{align}
The first term is then the expected longitudinal translation of $\psi_+$, and the last two terms vanish when the equation of motion $\Gamma^A \partial_A \psi_+ = 0$ holds.

The calculation of the commutator \eqref{eq:vectmultcomm2} on $\psi_-$ proceeds analogously. In a first step, one finds
\begin{align}
    \label{eq:Fierzmin1}
    \left[\delta_1, \delta_2\right] \psi_- &= -\frac12 \Gamma^{Aa} \left(\varepsilon_{+2} \bar{\varepsilon}_{+1} - \varepsilon_{+1} \bar{\varepsilon}_{+2} \right) \Gamma_a \partial_A \psi_- + \frac12 \Gamma^{Aa} \left(\varepsilon_{+2} \bar{\varepsilon}_{+1} - \varepsilon_{+1} \bar{\varepsilon}_{+2} \right) \Gamma_{A} \partial_a \psi_+ \nonumber \\ 
    & + \frac12 \Gamma^{AB} \left(\varepsilon_{-2} \bar{\varepsilon}_{+1} - \varepsilon_{-1} \bar{\varepsilon}_{+2} \right) \Gamma_{A} \partial_{B} \psi_+ - \frac12 \Gamma^{Aa} \left(\varepsilon_{+2} \bar{\varepsilon}_{-1} - \varepsilon_{+1} \bar{\varepsilon}_{-2} \right) \Gamma_{a} \partial_{A} \psi_+ \,.
\end{align}
The first two terms can be simplified with the Fierz relation \eqref{eq:Fierzpp} and the gamma-matrix identities
\begin{align}
    \Gamma^a \Gamma^{bcde} \Gamma_a = 0 \,, \qquad \qquad \Gamma^{A} \Gamma^{B} \Gamma_{A} = 0 \,,
\end{align}
to 
\begin{align}
    \frac12 \bar{\varepsilon}_{+2} \Gamma_{B} \varepsilon_{+1} \Gamma^{A} \Gamma^{B} \partial_{A} \psi_- = \frac12 \bar{\varepsilon}_{+2} \Gamma_B \varepsilon_{+1} \Gamma^{AB} \partial_{A} \psi_- + \frac12 \bar{\varepsilon}_{+2} \Gamma^{A} \varepsilon_{+1} \partial_{A} \psi_- \,.
\end{align}
Using similar manipulations as in \eqref{eq:wvduality}, one sees that the first term on the right-hand side is equal to the second one. So, one finds that the first two terms of the right-hand side of \eqref{eq:Fierzmin1} give a longitudinal translation of $\psi_-$:
\begin{align}
    \bar{\varepsilon}_{+2} \Gamma^A \varepsilon_{+1} \partial_A \psi_- \,.
\end{align}
The last two terms can be rewritten using the Fierz relations:
\begin{align}
    \varepsilon_{-2} \bar{\varepsilon}_{+1} &= - \frac18 \bar{\varepsilon}_{+1} \Gamma_{a} \varepsilon_{-2} \Gamma^{a} P_L P_-(1) + \frac{1}{64} \bar{\varepsilon}_{+1} \Gamma_{abc} \varepsilon_{-2} \Gamma^{abc} P_L P_-(1) \nonumber \\ & \qquad - \frac{1}{3840} \bar{\varepsilon}_{+1} \Gamma_{a_1\cdots a_5} \varepsilon_{-2} \Gamma^{a_1 \cdots a_5} P_L P_-(1) \,, \nonumber \\
    \varepsilon_{+2} \bar{\varepsilon}_{-1} &= - \frac18 \bar{\varepsilon}_{-1} \Gamma_{a} \varepsilon_{+2} \Gamma^{a} P_L P_+(1) + \frac{1}{64} \bar{\varepsilon}_{-1} \Gamma_{abc} \varepsilon_{+2} \Gamma^{abc} P_L P_+(1) \nonumber \\ & \qquad - \frac{1}{3840} \bar{\varepsilon}_{-1} \Gamma_{a_1\cdots a_5} \varepsilon_{+2} \Gamma^{a_1 \cdots a_5} P_L P_+(1) \,.
\end{align}
The commutator of two supersymmetry transformations on $\psi_-$ is then found to be given by
\begin{align}
    \left[\delta_1, \delta_2\right] \psi_- &= \bar{\varepsilon}_{+2} \Gamma^A \varepsilon_{+1} \partial_A \psi_- + \frac{7}{16} \left(\bar{\varepsilon}_{+1} \Gamma_a \varepsilon_{-2}  - \bar{\varepsilon}_{+2} \Gamma_{a} \varepsilon_{-1} \right) \Gamma^{a} \Gamma^{A} \partial_{A} \psi_+ \nonumber \\ & \qquad + \frac{1}{128} \left(\bar{\varepsilon}_{+1} \Gamma_{abc} \varepsilon_{-2} - \bar{\varepsilon}_{+2} \Gamma_{abc} \varepsilon_{-1} \right) \Gamma^{abc} \Gamma^{A} \partial_{A} \psi_+ \nonumber \\ & \qquad - \frac{1}{7680} \left(\bar{\varepsilon}_{+1} \Gamma_{a_1\cdots a_5} \varepsilon_{-2} - \bar{\varepsilon}_{+2} \Gamma_{a_1 \cdots a_5} \varepsilon_{-1} \right) \Gamma^{a_1 \cdots a_5} \Gamma^A \partial_A \psi_+ \,.
\end{align}
The last three terms vanish when the equation of motion $\Gamma^{A} \partial_{A} \psi_+ = 0$ holds.

\section{The particle $D=4$ Wess-Zumino multiplet} \label{app:particleWZ}

The ``electric'' Carroll Wess-Zumino model (i.e., $p=0$, with boost-invariant Carroll fermions only) was previously discussed in \cite{Koutrolikos:2023evq}. Here, we review it in light of the irreducibility conditions.
The $D=4$, $\mathcal{N}=1$ Wess-Zumino multiplet is formulated in terms of (left- and right-handed Weyl projections of) a Majorana fermion $\Psi$. 
The consistency of using projection operators depends 
  on whether, if $\Psi$ is Majorana, the projected spinor $\Psi_+$ is Majorana too, i.e. $\Psi_+^\star = B\Psi_+$.  For $p=0, D=4$ we have
\begin{equation}
\Psi_+ \equiv \frac12 \big( \mathds{1} + \rmi \Gamma^0 \big)\Psi\,,
\end{equation}
whereas we find that $\Psi_+^\star$ is given by
\begin{equation}
\Psi_+^\star = \frac12 B\big(\mathds{1} -\rmi\eta \Gamma^0\big)\Psi\,.
\end{equation}
This shows that we must take $\eta=-1$, which is inconsistent with the value given in Table 1. Hence, we cannot use the projection operators and  we have to rescale the Majorana spinor $\Psi$  as a whole. Consequently, the spinor obtained in the Carroll limit is necessarily boost-invariant. 

The field content of the $D=4$, $\mathcal{N}=1$ massive Wess-Zumino multiplet was introduced in section 3. We refer the reader to that section for further details and notation.
The Lagrangian of the massive Wess-Zumino multiplet is,
\begin{eqnarray}
    \mathcal{L}_{\text{WZ}} = - \partial_{\hat A} Z \partial^{\hat A} \bar{Z} - \bar{\Psi} \Gamma^{\hat A} \partial_{\hat A} \Psi_L + F \bar{F} + \left(M F Z - \frac{M}{2} \bar{\Psi} \Psi_L + \text{h.c.} \right)\,,
\end{eqnarray}
where $M$ is a mass parameter. This Lagrangian is invariant under the supersymmetry transformations \eqref{eq:QWZ2nd}.
To take the particle Carroll limit, we decompose $\hat A = (0,a)$ and  redefine the spacetime coordinates $X^{\hat{A}}$, fields and mass parameter as follows:
\begin{subequations}
    \begin{align}
    Z &= \frac{z}{\omega} \, , & 
    \Psi &= \frac{\psi}{\sqrt{\omega}} \, , &
    F &= f \,, & 
    \epsilon &= \frac{\varepsilon}{\sqrt{\omega}}\, , \\
    X^0 &= \frac{t}{\omega} \, ,  & 
    X^a &= x^a \, , &
    M &= \omega m \, .
    \end{align}
\end{subequations}
Since we are rescaling the supersymmetry parameter as a whole, the superalgebra will correspond to the particle analogue of case 1 discussed in section \ref{sec:algebra}.
In the limit $\omega \to \infty$, the Lagrangian becomes
\begin{equation}
    \label{eq:elCarrollWZL}
   \mathcal{L}_{\text{Carroll WZ}} =  \dot{z} \dot{\bar{z}} - \bar{\psi} \Gamma^{0} \dot{\psi}_L + f \bar{f} + \left(m f z - \frac{m}{2}\bar{\psi} \psi_L + \text{h.c.} \right)\,,
\end{equation}
where `dot' denotes the derivative with respect to $t$. This  Carroll WZ Lagrangian is invariant under the following $\omega \rightarrow \infty$ limit of the supersymmetry transformations \eqref{eq:QWZ2nd}:
\begin{equation}
    \delta z = \frac{1}{\sqrt{2}} \bar{\varepsilon} \psi_L \, , \qquad
    \delta \psi_L = \frac{1}{\sqrt{2}} \left(\Gamma^{0} \dot{z}\,\varepsilon_R + f\varepsilon_L \right)\, ,\qquad
    \delta f = \frac{1}{\sqrt{2}} \bar{\varepsilon} \Gamma^{0} \dot{\psi}_L  \, .
\end{equation}
The commutator of two supersymmetry transformations yields a time translation:
\begin{align}
    [\delta(\varepsilon_1), \delta(\varepsilon_2)] = \frac12 \left(\bar{\varepsilon}_2 \Gamma^0 \varepsilon_1\right) \frac{\partial}{\partial t} \,,
\end{align}
defining a so-called ``electric'' Carroll superalgebra. Note that the above Carroll Wess-Zumino multiplet contains {\sl two} electric Carroll spin-0 particles, i.e.~particles with zero energy that do not move.

%%%%%%%%%%%%%%%% BIBLIOGRAPHY %%%%%%%%%%%%%%%%

%\bibliographystyle{nb}

%\bibliography{Biblio_Eric.bib}

\end{document}